\documentclass[aip,preprint]{revtex4-1}

\usepackage{amsmath,amssymb}
\usepackage{graphicx}%
\usepackage{xcolor}
\usepackage{hyperref}

\definecolor{urlcolor}{rgb}{0,.2,.5}
\definecolor{linkcolor}{rgb}{0,.15,.7}
\definecolor{citecolor}{rgb}{.12,.54,.11}

\hypersetup{breaklinks=true,colorlinks=true,urlcolor=urlcolor,linkcolor=linkcolor,citecolor=citecolor}

\let\rm\mathrm

\begin{document}

\title{Optimization of direct-drive implosions for economically feasible IFE systems}

\author{Igor V.\ Morozov}
\email{igor.morozov@hb11.energy}
\affiliation{HB11 Energy Holdings Pty Ltd, Sydney, NSW, Australia}
\affiliation{School of Mathematical and Physical Sciences, 
             Faculty of Science and Engineering, 
             Macquarie University, Sydney, Australia}

\author{Esmat Ghorbanpour}
\affiliation{HB11 Energy Holdings Pty Ltd, Sydney, NSW, Australia}
\affiliation{School of Electrical Engineering and Telecommunications, 
             Faculty of Engineering, UNSW Sydney, NSW, Australia}

\author{Alexander Fuerbach}
\affiliation{School of Mathematical and Physical Sciences, 
             Faculty of Science and Engineering, 
             Macquarie University, Sydney, Australia}

\author{Sergey Pikuz}
\affiliation{HB11 Energy Holdings Pty Ltd, Sydney, NSW, Australia}

\date{\today}

\begin{abstract}
Advances in high-power diode-pumped lasers would enable implosions of targets with a larger deuterium--tritium (DT) fuel mass and facilitate commercial viability of an inertial fusion energy (IFE) power plant due to lower target fabrication costs per unit of output energy. In this paper, the laser direct-drive implosions are studied using 1D radiation-hydrodynamic simulations with a modified Multi-IFE code. We consider the second harmonic of a Yb-doped solid-state laser at 515~nm. The target design and laser pulse parameters are optimized in three stages using Bayesian and COBYQA methods for incident laser energies on target from 1.5 to 15~MJ. An optimal fuel mass and maximum target gain are calculated for a constrained in-flight aspect ratio parameter (IFAR), which is used to characterize susceptibility to hydrodynamic instabilities in real multi-dimensional implosions. With a soft IFAR threshold of 10, the simulated target gain reaches 354 at 15~MJ for a DT fuel mass of 35~mg and a burnup fraction of about 45~\%. A stability correction is applied for 1D simulation results in the form of the gain degradation factor based on IFAR and fuel adiabat, which reduces the maximum target gain to 257. A simple techno-economic model assesses the conditions under which the proposed targets and laser systems could be used for electricity generation.
\end{abstract}

\maketitle

\section{Introduction}
\label{sec:intro}

Target gain above unity has been experimentally demonstrated in inertial confinement fusion (ICF) at the National Ignition Facility (NIF) using an indirect-drive approach~\cite{Abu-Shawareb:PRL2024,Edwards:RMPP2025}. In this approach, laser energy is converted into X-rays within a hohlraum, and the resulting radiation drives the implosion of a fuel capsule. Recent NIF experiments have achieved a fusion yield of 8.6~MJ from 2.08~MJ of incident laser energy~\cite{Clark:PRL2026}, while yields above 20~MJ (potentially as high as 50--70~MJ) have been projected for fully optimized implosions following the NIF Enhanced Yield Capability upgrade~\cite{Lindl:PP2026}. Although the use of a hohlraum relaxes the requirements on laser irradiation uniformity, conversion to X-rays entails substantial laser energy losses. These coupling losses, combined with the extreme complexity of manufacturing hohlraum target assemblies, create barriers that might be difficult to reconcile with economic power production.

In laser direct drive (LDD), the capsule is irradiated directly, offering higher laser-to-fuel coupling efficiency and simpler target assemblies~\cite{Campbell:PTRSA2021}. This approach is being actively developed, e.g., at the OMEGA laser facility~\cite{Gopalaswamy:NP2024}, in fast-ignition experiments using GEKKO XII and LFEX~\cite{Sakata:NC2018}, and through the European HiPER+ initiative~\cite{Tikhonchuk:PTA2020,Batani:HPLSE2023}.

Direct drive nevertheless faces a higher risk of instabilities due to irradiation nonuniformity, laser--plasma interaction, and target-fabrication issues. In particular, cross-beam energy transfer can substantially reduce the ablation pressure, while stimulated Raman scattering and two-plasmon decay can generate hot electrons that preheat the fuel. Broadband laser systems are predicted to mitigate these effects, although experimental validation at ignition-relevant conditions is still pending~\cite{Blackman:PRE2024,Froula:PP2025}.

Advances in high-energy amplification, temporal pulse shaping, frequency conversion, and beam smoothing played an essential role in achieving ignition~\cite{DiNicola:HEDP2024,Froula:PP2025}. Further development toward inertial fusion energy requires efficient operation at high repetition rates, making diode-pumped solid-state lasers (DPSSL) a promising driver technology~\cite{Crump:OE2025}. Among the candidates, ytterbium-doped yttrium aluminum garnet (Yb:YAG) lasers combine efficient diode pumping with low quantum-defect heating, while cryogenic cooling further improves heat transport and reduces thermally induced optical distortions~\cite{Sui:AS2022}. Recent cryogenically cooled Yb:YAG amplifiers have demonstrated 200~J pulses at 10~Hz~\cite{Morita:OC2026}, illustrating progress toward high-energy, repetitive drivers. Another pathway involves modern excimer lasers~\cite{Obenschain:PTA2020,Galloway:PSPIE2025}.

A predicted increase in laser pulse energy and improved coupling in LDD can permit larger fuel masses to be imploded, supporting high fusion yields and gains at relatively high fuel adiabats, reduced hot spot ignition pressures, and smaller convergence ratios~\cite{Campbell:PTRSA2021,Mehlhorn:PP2024}. At a given fusion power plant output, a higher yield per target reduces the required target production rate and therefore lowers fabrication costs per unit of fusion energy~\cite{Mehlhorn:PP2024,Ribeyre:AA2025}.

Some of the economic models developed for a future fusion power plant~\cite{Hawker:PTA2020,Whyte:JFE2026} support this statement and are able quantify the effect of the elevated laser energy and fuel mass in a capsule. However, these models are missing the crucial information about the maximum target gain and optimal fuel mass depending on the input laser energy, while theoretical extrapolations of these quantities could be incomplete or inaccurate. Thus, the main aim of this work is to estimate these dependencies using radiation-hydrodynamic simulations.

Although most of the published LDD implosion studies available in the literature are related to laser pulse energies around 2~MJ accessible at the NIF-scale setups and target fuel masses from 1 to 3~mg of DT, there are some simulations and scaling models that go beyond these limits. One-dimensional DUED and CHIC hydrodynamic simulations of shock ignition in scaled HiPER-type targets have explored how larger fuel masses can improve gain or ignition margins, subject to instability constraints~\cite{Atzeni:NJP2013,Lafon:PP2010,Lafon:PP2013}. Atzeni et al. reported a gain of 205 for an 8.6~mg DT target driven by a 2.87~MJ, 527~nm laser pulse~\cite{Atzeni:NJP2013}. For liquid-layer DT capsules, Paddock et al. predicted the gain of 54 at 8.48~MJ and a convergence ratio of~15.7 using 1D HYADES simulations~\cite{Paddock:PTRSA2021}. More recently, LILAC 1D hydrodynamic simulations spanning initial fuel masses of $0.8-7$~mg and 351-nm laser energies of $1-8$~MJ provided scaling laws for gain, assuming coupling improvements from broadband irradiation and focal-spot zooming~\cite{Trickey:PP2024}. LDD experiments at the OMEGA laser found that neutron yield and areal density increased even more strongly with target radius than earlier scaling estimates suggested~\cite{Thomas:PRL2026}. However, there are no systematic studies on the laser pulse energies and target sizes that result in fusion yields up to $3-5$~GJ. 

In this work, we consider LDD implosions with central hot spot ignition for the laser energies from 1.5 to 15~MJ, while the optimal fuel mass is determined to maximize the gain with instability-related constraints. We propose to use the second harmonic of a Yb:YAG laser with $\lambda = 515$~nm. Efficient frequency doubling of high-energy, high repetition rate nanosecond Yb:YAG pulses has already been demonstrated~\cite{Divoky:HPLSE2023}. Compared to the ultraviolet third harmonic of DPSSL or the excimer laser source, the green-light operation offers higher damage thresholds for optics and frequency-conversion crystals. A longer wavelength can also reduce laser imprint by increasing the separation between the laser energy-deposition region and the ablation front, thereby enhancing thermal smoothing~\cite{Pineau:PP2025}, although its strength also depends on the target and laser conditions~\cite{Schmitt:PP2023}. At the same time, the advantages of using the longer wavelength must be balanced against weaker coupling and increased susceptibility to the laser--plasma instabilities~\cite{Atzeni:PP2012,Schmitt:PP2023,Broenner:PP2026}.

Radiation-hydrodynamic simulations have supported ICF target design since the 1970s. Although modern codes enable 3D calculations~\cite{Wu:ECMX2026}, computationally efficient 1D simulations remain valuable for design and optimization, where constraints on the in-flight aspect ratio (IFAR), implosion adiabat, peak laser intensity, and related parameters help screen these designs for susceptibility to hydrodynamic and laser--plasma instabilities. Subsequent comparisons with 2D simulations show reasonable agreement in yield or implosion trajectory for selected cases~\cite{Atzeni:NF2009,Olson:PP2021}, but some gain or yield degradation in others~\cite{Schmitt:FST2009,Belkov:PPCF2019,Obenschain:PTA2020,Olson:NF2026}.

In the present paper, we use 1D radiation-hydrodynamic simulations for the proof of concept. For this purpose, an open-source MULTI-IFE code~\cite{Ramis:CPC2016} was modified as described in Sec.~\ref{sec:hydrosim}. Versions of this code have also been used in recent LDD studies of hot spot, shock, and fast ignition schemes~\cite{Li:PPCF2024,Wei:JFE2024,Temporal:JPP2024,Li:NF2025,Broenner:PP2025,Broenner:PP2026,Cheng:PST2026,Wen:PS2026} as its computational efficiency makes it particularly well suited to parameter scans and optimization.

A traditional physics-guided target and laser pulse design relies on controlling the strength and timing of converging shocks to achieve efficient compression~\cite{Herrmann:PP2001}. For instance, self-similar solutions for stacked-shock implosions provide an analytical benchmark~\cite{Murakami:PRE2025}. Nowadays, such design strategies are increasingly complemented by automated optimization coupled to 1D or 2D hydrodynamic simulations, including genetic algorithms~\cite{Lei:NF2026,Cheng:PST2026,Wei:JFE2024}, particle swarm method~\cite{Broenner:PP2025,Broenner:PP2026,Lee:PP2026}, Bayesian optimization~\cite{Li:PPCF2024,Lees:PP2025,Gopalaswamy:PRR2025,Crilly:PP2026,Lee:PP2026}, and other methods. As an example, Li et al.~\cite{Li:PPCF2024} revisited manually optimized target designs from previous works using random walk and Bayesian optimization and obtained areal density increases of roughly 15--150~\% across four automated benchmark designs.

The preferred optimization method depends on the dimensionality of the search space and the available computational resources. For the low-convergence-ratio implosions studied by Lee et al.~\cite{Lee:PP2026}, Bayesian optimization required fewer simulations on average than swarm optimization, but it becomes increasingly computationally expensive in high-dimensional parameter spaces.

The automated optimization algorithms typically parameterize laser pulse shapes using node powers and times or step heights and durations, while target variables include layer radii, thicknesses, and, in some cases, densities. Examples include 6- and 8-parameter pulse optimizations~\cite{Lee:PP2026} and joint target--pulse searches with 24 and 28 parameters~\cite{Li:PPCF2024}. The candidates for the objective function are fusion yield or gain, the fuel areal density at stagnation, particularly for fast-ignition compression~\cite{Broenner:PP2025,Lee:PP2026}, and a generalized Lawson parameter~\cite{Gopalaswamy:PRR2025}.

In the present work, we use a three-stage optimization process with Bayesian optimization in the first stage and the COBYQA method in two subsequent stages. The search is performed in a seven-dimensional parameter space comprising three target-geometry parameters and four laser pulse-shape parameters. The objective function includes the target gain and the IFAR parameter value.

The paper is organized as follows. Section~\ref{sec:method} describes the simulations, target and pulse parametrizations, and optimization procedure. Section~\ref{sec:results} presents the optimized designs, compares them with available theoretical scaling models, and estimates gain degradation related to a stability factor. Section~\ref{sec:economics} presents a simple economic model to assess electricity costs using the fitted gain and fuel mass dependencies. Calculation details for IFAR, fuel adiabat, and ablation pressure are given in Appendix~\ref{sec:ifar}. Hot spot parameters and ignition criteria are analyzed in Appendix~\ref{sec:hotspot}. Appendices~\ref{sec:fwhm} and~\ref{sec:gasdens} examine the effects of focal-spot size and initial DT gas density, respectively.

\section{Simulation parameters and optimization algorithm}
\label{sec:method}

\subsection{Radiation-hydrodynamic simulations}
\label{sec:hydrosim}

Multi-IFE is a 1D Lagrangian hydrodynamics code widely used to simulate LDD implosions~\cite{Ramis:CPC2016}. It features two-temperature electron--ion hydrodynamics, flux-limited thermal conduction, multigroup radiation transport, three-dimensional laser ray tracing and absorption. For $\alpha$-particle energy deposition, it uses a diffusion model, which is less accurate than Monte Carlo particle tracking, as implemented, e.g., in Prism's HELIOS code~\cite{MacFarlane:JQSRT2006}, but reduces runtime. In a representative implosion simulation with 1.7~mg of DT fuel and 240 spatial cells, Multi-IFE ran about 100 times faster than HELIOS version~11.0.0. This speed makes Multi-IFE well suited to parameter scans and automated optimization.

We slightly modified the original Multi-IFE code to improve the accuracy and efficiency of the simulations used in the optimization process. First, a cell-mass balancing algorithm was introduced to smooth variations in cell mass within layers and across layer interfaces. Each layer is automatically assigned a number of cells based on its thickness or mass (see Sec.~\ref{sec:optalg}). Second, the output interval was set to be variable. In a typical run, it is 500~ps at the start of the implosion, then decreases to 50~ps once 94\% of the laser pulse duration has elapsed, and further decreases to 5~ps near stagnation and bang time. Third, we compiled the Multi-IFE code as a shared library, which is called from a Python framework during optimization to reduce input and output overhead.

The original adaptive time-stepping controller was used with the time step adjustments determined by the nominal variations of density, electron temperature, and ion temperature. The initial time step was $10^{-12}$~s, with lower and upper limits of $10^{-16}$~s and $10^{-10}$~s, respectively. The simulation stops after the fusion reaction rate reaches its peak and falls below $10^{-6}$ of that value. This cutoff is chosen to keep the omitted contribution to the total fusion yield below the numerical error. Once the optimization identifies an optimal design, a full Multi-IFE simulation is performed for that design.

The thermal flux limit factor was set to 0.1. We used the FEOS code~\cite{Faik:CPC2018} to generate the equation-of-state (EOS) tables and imported the opacity tables from PROPACEOS~\cite{MacFarlane:JQSRT2006}.

\subsection{Target geometry}
\label{sec:target}

\begin{figure}[htb]
  \centering
  \includegraphics[width=0.5\columnwidth]{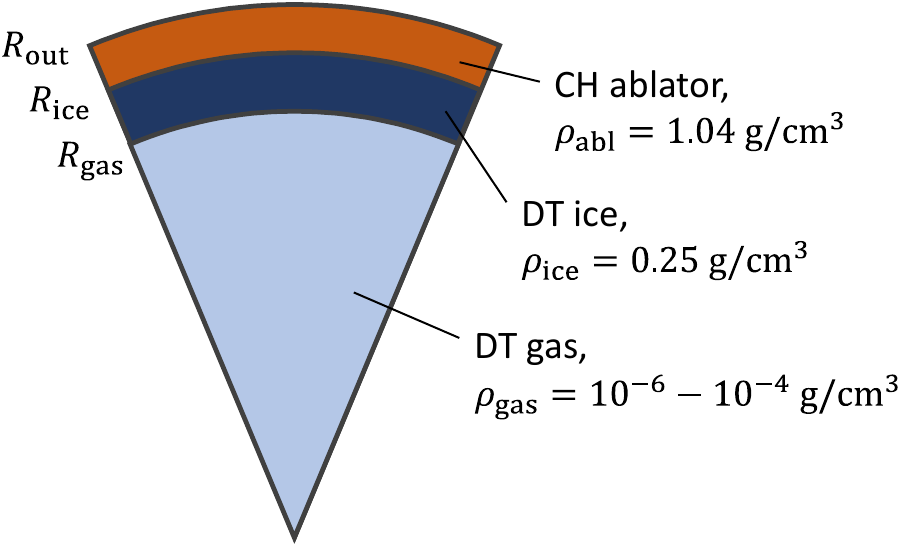}
  \caption{\label{fig:target-design}Initial target geometry and layer densities.}
\end{figure}

The spherical ICF target in our simulations consists of a central DT gas cavity, a DT ice shell, and an outer plastic (CH) ablator~\cite{Atzeni:book2004,Li:PPCF2024,Demchenko:PP2024,Cheng:PST2026,Crilly:PP2026,Broenner:PP2026,Mateo:PRE2026}. Figure~\ref{fig:target-design} shows the initial geometry and densities. The initial densities of the layers are fixed at $\rho_\rm{gas} = 0.1$~mg/cm$^3$, $\rho_\rm{ice}=0.25$~g/cm$^3$, and $\rho_\rm{abl}=1.04$~g/cm$^3$, respectively, while the gas densities of $\rho_\rm{gas} = 0.01$ and 0.001~mg/cm$^3$ are also considered for comparison.

The geometry is specified by the gas cavity radius $R_\rm{gas}$, the total DT fuel mass $m^{}_\rm{DT}$, and the ablator thickness $\Delta_\rm{abl} = R_\rm{out} - R_\rm{ice}$, where $R_\rm{ice}$ is the outer radius of the ice shell. The fuel mass includes both the gas and the ice,
\begin{equation}
  m^{}_\rm{DT} = \frac{4\pi}{3}
  \left[\rho_\rm{gas} R_\rm{gas}^3
  + \rho_\rm{ice} \left(R_\rm{ice}^3 - R_\rm{gas}^3\right)\right].
\end{equation}
Other parameters referenced below include the thickness of the solid DT layer $\Delta_\rm{ice} = R_\rm{ice} - R_\rm{gas}$ and the ablator mass $m_\rm{abl} = (4\pi/3) \rho_\rm{abl} (R_\rm{out}^3 - R_\rm{ice}^3)$.

Alternative ablators include plastic foams loaded with frozen DT~\cite{Clark:NF2007,Perkins:PRL2009,Schmitt:FST2009,Obenschain:PTA2020,Trickey:PP2024,Broenner:PP2025,Broenner:PP2026}. Foams and lattices wetted with liquid DT can also serve as fuel layers~\cite{Paddock:JPP2022,Olson:PP2021,Olson:NF2026}. Other designs use deuterated plastic (CD) ablators or inner shells~\cite{Goncharov:PP2014,Lees:PP2025,Nagatomo:NF2024,Paddock:PTRSA2021,Lee:PP2026,Mateo:PRE2026} or thin aluminum coatings~\cite{Zhou:PRL2007,BenTayeb:PP2024}.

\subsection{Parametrization of the laser pulse}
\label{sec:laser}

Published parametrizations of the laser power temporal profile include linearly or spline-interpolated nodes~\cite{Li:PPCF2024,Wei:JFE2024,Cheng:PST2026,Lei:NF2026,Broenner:PP2026,Lee:PP2026}, step-like profiles with fixed or variable step amplitudes~\cite{Nagatomo:NF2024,Lee:PP2026}, and analytical functions related to particular laser systems~\cite{Gopalaswamy:PRR2025,Crilly:PP2026}.

\begin{figure}[htb]
  \centering
  \includegraphics[width=0.55\columnwidth]{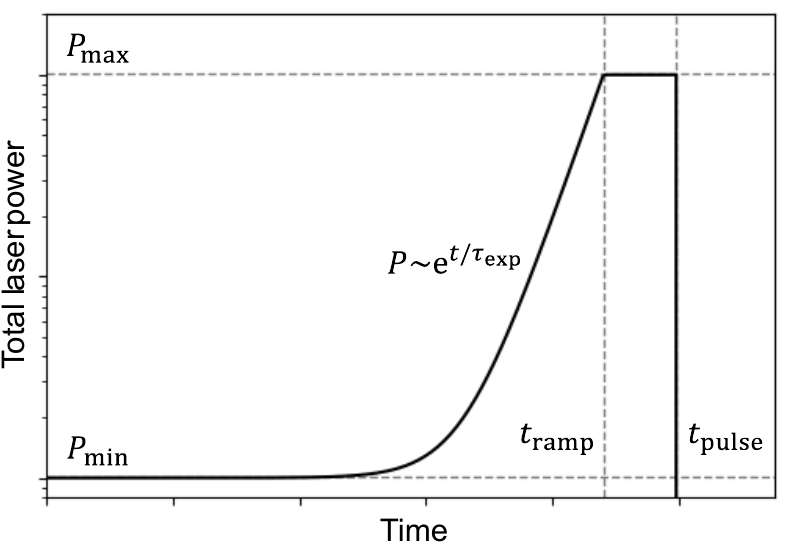}
  \caption{\label{fig:laser-pulse-exp}Temporal profile of the laser pulse.}
\end{figure}

As the main purpose of this work is to obtain a general scaling for large fuel masses and laser energies, we use an idealized laser pulse profile, as shown in Fig.~\ref{fig:laser-pulse-exp}. It consists of an exponential ramp followed by a plateau:
\begin{equation}\label{eq:pulseshape}
  P(t) =
  \begin{cases}
    P_\rm{min} + \left(P_\rm{max}-P_\rm{min}\right)
      \exp\left(\dfrac{t-t_\rm{ramp}}{\tau_\rm{exp}}\right),
    & 0 \leq t < t_\rm{ramp}, \\
    P_\rm{max}, & t_\rm{ramp} \leq t < t_\rm{pulse},
  \end{cases}
\end{equation}
where $P_\rm{min}$ is the baseline (foot) power, $P_\rm{max}$ is the peak power, $\tau_\rm{exp}$ is the exponential rise time constant, and $t_\rm{ramp}$ and $t_\rm{pulse}$ are the ramp and total pulse durations, respectively. The power is normalized to the prescribed pulse energy. In Multi-IFE, the profile~\eqref{eq:pulseshape} is tabulated using $\sim 60$ nodes; the power falls linearly to zero over the final 1~ps.

More elaborate pulses can include an initial picket for adiabat shaping~\cite{Atzeni:NF2009,Demchenko:PP2024,Mateo:PRE2026,Broenner:PP2026}. In this work, we avoid using pickets and complicated laser profiles to keep the number of parameters low and clarify their general trends with respect to the pulse energy.

The averaged radial intensity in the focal plane is described by the super-Gaussian distribution $I(r) \sim \exp\{-(r/\sigma)^n\}$. This form describes measured OMEGA beam profiles~\cite{Gopalaswamy:PRR2025}; other simulation studies~\cite{Demchenko:PP2024,Broenner:PP2025,Cheng:PST2026} have used exponents ranging from $n = 2$ (Gaussian) to $n = 16$. We use $n = 8$ and $s^{}_\rm{FWHM} \approx 1.91 \sigma = 1.0$~mm, while $s^{}_\rm{FWHM} = 0.5$, 2.0, and 3.0~mm are taken for comparison.

In 1D simulations, a large spot size can reduce laser coupling because rays miss the absorbing region when the plasma contracts. Decreasing the value of $s^{}_\rm{FWHM}$ below a certain limit ($s^{}_\rm{FWHM} \le 1$~mm for the target parameters considered here, see Appendix~\ref{sec:fwhm}) has little effect on the simulated gain, although in a real multi-beam system it can require an unpractically high number of beamlines and increase irradiation nonuniformity. In this case, the focal-spot zooming technique can combine a broad initial spot with a narrower spot later in the implosion to reduce refractive losses~\cite{Schmitt:FST2009,Goncharov:PP2014,Obenschain:PTA2020,Schmitt:PP2023,Trickey:PP2024,Broenner:PP2026}. Since a detailed study of the spatial beam profile for real lasers and implementations of the zooming technique is beyond the scope of this paper, we use a fixed value of $s^{}_\rm{FWHM}$, while noting that in a real laser system, zooming may be applied to reduce the initial number of beams and provide smoother irradiation of the uncompressed target.

The technical number of rays used for ray tracing in Multi-IFE is set to 128. The number of physical beamlines needed to illuminate the capsule is estimated separately in the spot-size scan (Appendix~\ref{sec:fwhm}).

\subsection{Optimization parameters and objective functions}
\label{sec:optpar}

At a given laser pulse energy $E_\rm{L}$, we optimize three target geometry parameters (Sec.~\ref{sec:target}) and four parameters of the laser pulse profile (Sec.~\ref{sec:laser}). Table~\ref{tab:optpar} lists all optimization parameters and their bounds.

\begin{table}[htb]
  \caption{\label{tab:optpar}Optimization parameters and search bounds.}
  \begin{ruledtabular}
  \begin{tabular}{llcc}
    Optimization parameter & Symbol or expression & Lower bound & Upper bound \\
    \hline
    Ablator thickness, $\mu$m & $\Delta_\rm{abl}$ & 25 & 140 \\
    Gas cavity radius, mm & $R_\rm{gas}$ & 0.5 & 4 \\
    Total fuel mass, mg & $m^{}_\rm{DT}$ & 0.2 & 60 \\
    Pulse duration, ns & $t_\rm{pulse}$ & 5 & 130 \\
    Plateau fraction & $\frac{t_\rm{pulse} - t_\rm{ramp}}{t_\rm{pulse}}$ & 0.005 & 0.2 \\
    Ramp time relative to ramp duration & $\tau_\rm{exp}/t_\rm{ramp}$ & 0.03 & 0.12 \\
    Peak-to-baseline power ratio & $P_\rm{max}/P_\rm{min}$ & 50 & 1000 \\
  \end{tabular}
  \end{ruledtabular}
\end{table}

Two objective functions are used for optimization. The first maximizes the total fusion yield $Y$, which is equivalent to maximizing the target gain at a fixed laser pulse energy. Technically, the optimizer minimizes the objective function, so we write
\begin{equation}\label{eq:objY}
  f_\rm{obj}(Y) = -Y.
\end{equation}

\begin{figure}[htb]
  \centering
  \includegraphics[width=0.55\columnwidth]{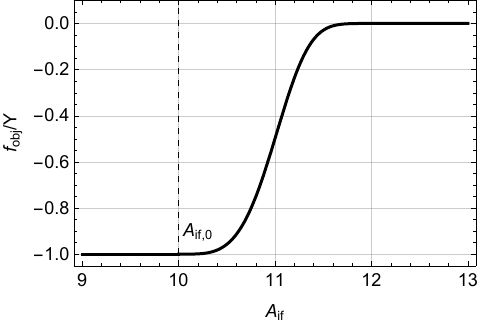}
  \caption{\label{fig:obj-funct}Normalized objective function $f_\rm{obj}/Y$ depending on the IFAR parameter for $A_\rm{if,0} = 10$, $\eta = 0.5$, and $\beta = 4$.}
\end{figure}

The second objective function has an additional penalty for designs in which the in-flight aspect ratio $A_\rm{if}$ exceeds the prescribed threshold $A_\rm{if,0}$,
\begin{equation}\label{eq:objIY}
  f_\rm{obj}(Y, A_\rm{if}) =
  \begin{cases}
    -Y, & A_\rm{if} \leq A_\rm{if,0}, \\
    -Y(1 - \eta)^{(A_\rm{if} - A_\rm{if,0})^\beta}, & A_\rm{if} > A_\rm{if,0}.
  \end{cases}
\end{equation}
We use $\eta = 0.5$ and $\beta = 4$ in the current optimization campaign. It corresponds to a soft limit (see Fig.~\ref{fig:obj-funct}), which allows the optimizer to trade a small increase in IFAR for a higher yield. At the same time, a softer limit improves the optimization convergence. The details of IFAR calculation are given in Appendix~\ref{sec:ifar}.

\subsection{Optimization algorithm}
\label{sec:optalg}

At each laser pulse energy, we optimize the target and pulse parameters in three stages. Each parameter is scaled to the interval $[0,1]$ using the bounds in Table~\ref{tab:optpar} or a narrower range when the optimal values can be estimated.

In Stage~1, 200--300 independent runs are performed with different random seeds. Each run begins with 32 initial evaluations, with Sobol sampling used to explore the parameter space. Then Bayesian optimization selects subsequent points using a lower confidence bound (LCB) acquisition function with $\kappa=2$. Each run performs 450--500 objective evaluations in total.

The results of Stage~1 are ranked by their lowest objective values, and the 25 best designs are used as starting points for Stage~2. This stage uses COBYQA (Constrained Optimization by Quadratic Approximations), a derivative-free trust-region method, with initial and final trust-region radii of 0.02 and 0.001, respectively. Each run is limited to 400 objective evaluations and typically reaches the final radius after about 200.

Stage~3 starts from the five designs with the lowest Stage~2 objective values and uses COBYQA on a finer radial mesh. The initial and final trust-region radii are 0.02 and 0.0005, respectively. Finally, at each pulse energy, we select the design with the lowest objective value obtained in Stage~3.

To reduce computational cost, Stages~1 and~2 use fewer radial cells for Multi-IFE simulations than Stage~3. For each layer, the cell count is calculated by linear interpolation within prescribed bounds as shown in Table~\ref{tab:cellnum}.

\begin{table}[htb]
  \caption{\label{tab:cellnum}Ranges of radial cell counts by layer and optimization stage.}
  \begin{ruledtabular}
  \begin{tabular}{lccl}
    Target layer & $N_\rm{cells}$ in Stages~1--2 & $N_\rm{cells}$ in Stage~3 & Interpolation variable \\
    \hline
    DT gas & 45--80 & 45--100 & Cavity radius $R_\rm{gas}$ \\
    DT ice & 155--185 & 195--240 & Total fuel mass $m^{}_\rm{DT}$ \\
    CH ablator & 140--260 & 140--460 & Ablator thickness $\Delta_\rm{abl}$ \\
    Total & 340--525 & 380--800 \\
  \end{tabular}
  \end{ruledtabular}
\end{table}

\begin{figure}[htb]
  \centering
  \includegraphics[width=0.6\columnwidth]{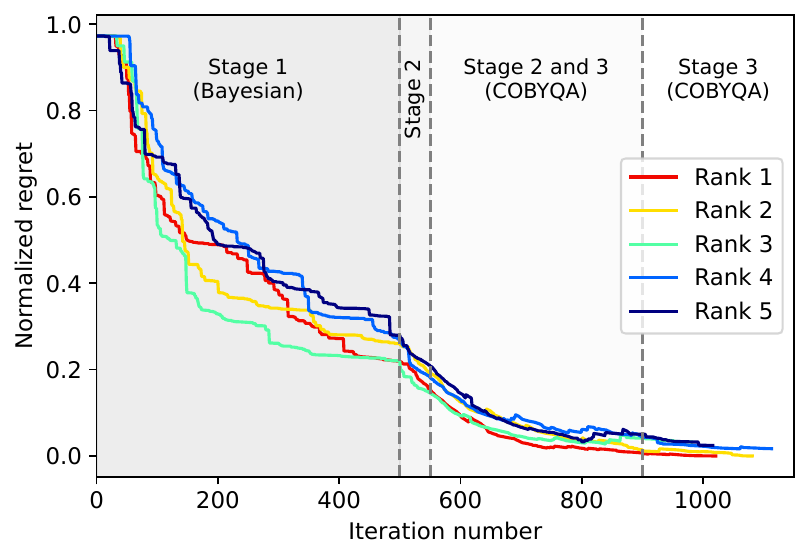}
  \caption{\label{fig:regret-iteration}Mean normalized regret versus cumulative objective evaluations for the five ranked optimization trajectories. The objective function~\eqref{eq:objIY} is used with $A_\rm{if,0} = 10$.}
\end{figure}

Figure~\ref{fig:regret-iteration} shows typical convergence for the IFAR-penalized objective function with the iteration number. The normalized regret at a given evaluation is
\begin{equation}
  R = \frac{f_\rm{best} - f_\rm{min}}{|f_\rm{min}|},
\end{equation}
where $f_\rm{best}$ is the best objective value available at that evaluation and $f_\rm{min}$ is the lowest objective value found for the same pulse energy. Each curve shows the regret for one of the five ranked trajectories, averaged over 16 laser pulse energies from 1.5 to 15~MJ. Stages~2 and~3 overlap in the figure because Stage~2 ends after different numbers of evaluations across runs.

As seen from Fig.~\ref{fig:regret-iteration}, the regret decreases more slowly toward the end of Stage~1 (500 iterations in this example), which indicates the saturation of the Bayesian optimizer. Switching to the COBYQA algorithm in Stage~2 allows us to improve the results significantly. Stage~3 adds about 150 evaluations per run and brings the mean regret down to a few percent.

\section{Optimization results}
\label{sec:results}

\subsection{Optimal target design with and without IFAR constraint}
\label{sec:optpar-leng}

\begin{figure}[htb]
  \centering
  \includegraphics[width=0.95\columnwidth]{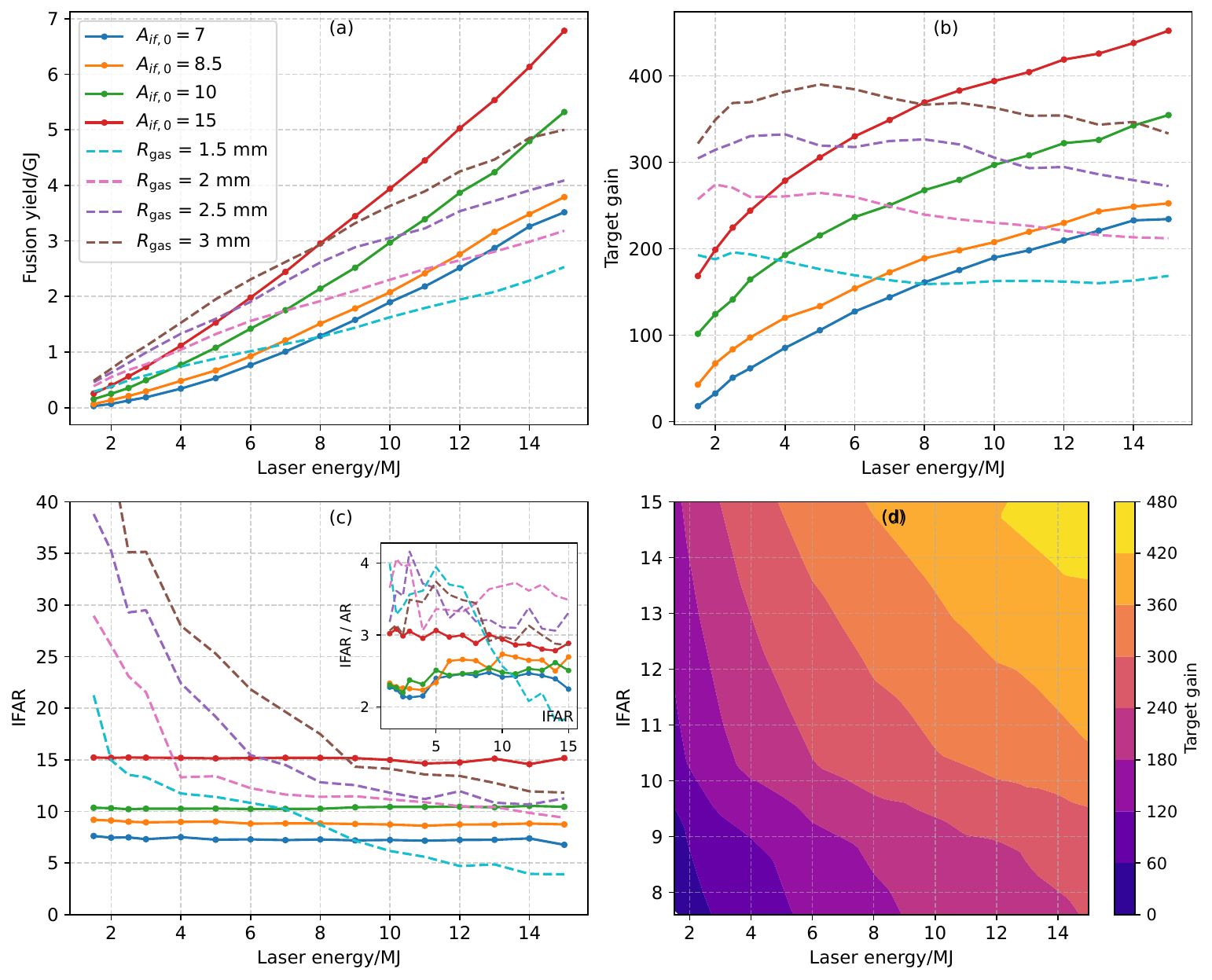}
  \caption{\label{fig:gain-leng}
  (a)~Fusion yield $Y$,
  (b)~target gain $G$, and
  (c)~calculated IFAR parameter $A_\rm{if}$
  depending on the laser pulse energy $E_\rm{L}$ for optimization with a limited IFAR value (solid lines with points) and a fixed gas cavity radius (dashed lines). Inset in (c) shows the relation between in-flight and initial aspect ratios.
  (d)~Contour plot for the target gain depending on the laser energy and IFAR.}
\end{figure}

\begin{figure}[hb]
  \centering
  \includegraphics[width=\columnwidth]{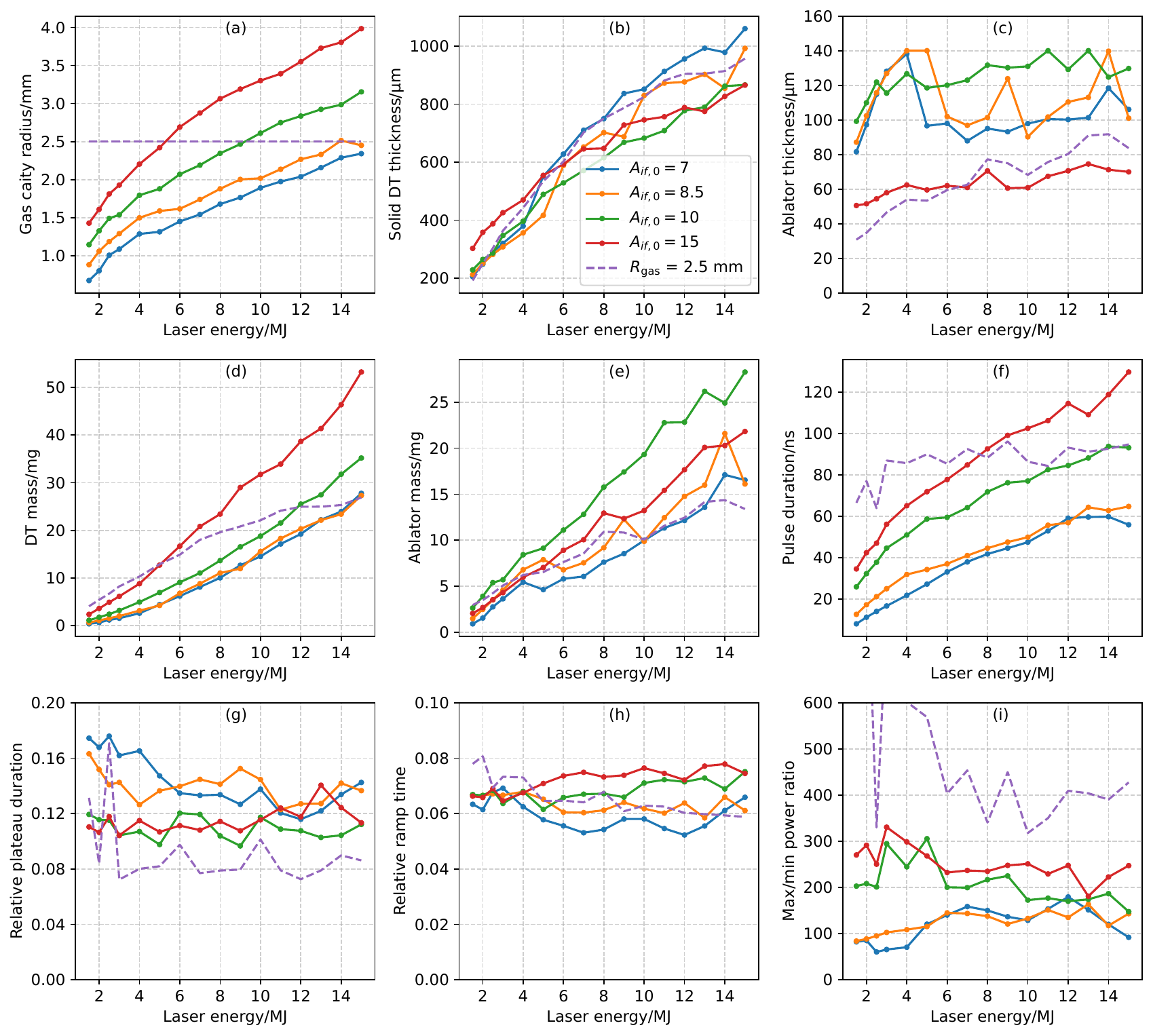}
  \caption{\label{fig:optpar-leng}Optimal parameters for the results presented in Fig.~\protect\ref{fig:gain-leng} depending on the laser pulse energy $E_\rm{L}$:
  (a)~gas cavity radius $R_\rm{gas}$,
  (b)~solid DT thickness $\Delta_\rm{ice}$,
  (c)~ablator thickness $\Delta_\rm{abl}$,
  (d)~DT mass $m^{}_\rm{DT}$, 
  (e)~ablator mass $m_\rm{abl}$,
  (f)~laser pulse duration $t_\rm{pulse}$,
  (g)~plateau fraction $(t_\rm{pulse} - t_\rm{ramp})/t_\rm{pulse}$,
  (h)~exponential time constant relative to ramp duration $\tau_\rm{exp}/t_\rm{ramp}$, and
  (i)~peak-to-baseline power ratio $P_\rm{max}/P_\rm{min}$.
  Only one curve is shown for the fixed $R_\rm{gas}$ value compared to Fig.~\protect\ref{fig:gain-leng}.}
\end{figure}

The optimization results obtained using both types of objective functions (Eqs.~\eqref{eq:objIY} and~\eqref{eq:objY}) are presented in Fig.~\ref{fig:gain-leng}. The corresponding optimal parameters of the target geometry and laser pulse shape are given in Fig.~\ref{fig:optpar-leng}. Solid lines in both figures correspond to the objective~\eqref{eq:objIY} with an additional penalty for the IFAR parameter above the limit $A_\rm{if,0}$. As seen from Fig.~\ref{fig:gain-leng}(c), the achieved IFAR is generally close to $A_\rm{if,0}$ with small fluctuations. Maximizing the fusion yield alone with Eq.~\eqref{eq:objY} at several fixed values of $R_\rm{gas}$ gives a wider range of IFAR values, as shown by the dashed lines. For the solid curves, $R_\rm{gas}$ is variable (Fig.~\ref{fig:optpar-leng}(a)).

The target gain increases with laser energy in the IFAR-penalized calculations and remains nearly at the same level when $R_\rm{gas}$ is fixed and IFAR is unconstrained (Fig.~\ref{fig:gain-leng}(b)). The trade-off between the gain and the IFAR parameter is also illustrated in the contour plot in Fig.~\ref{fig:gain-leng}(d).

As expected, the optimal masses of DT and ablator material increase with the increase of the laser energy along with the radii of the layers (Fig.~\ref{fig:optpar-leng}(a)--(e)). Raising the IFAR limit allows one to implode a larger fuel mass (Fig.~\ref{fig:optpar-leng}(d)). The increase of $m^{}_\rm{DT}$ with $A_\rm{if,0}$ is mainly due to larger optimal gas cavity radii, while the thickness of the DT ice shell is less sensitive to the IFAR limit. Interestingly, the ablator thickness varies with the IFAR threshold but shows no clear dependence on laser energy for $A_\rm{if,0}$ from 7 to 10.

The laser pulse duration increases with target size, while the relative plateau and ramp times vary less (Fig.~\ref{fig:optpar-leng}(f)--(h)). Limiting the IFAR value also reduces the peak-to-foot laser power ratio (Fig.~\ref{fig:optpar-leng}(i)).

As seen from inset in Fig.~\ref{fig:gain-leng}(c), the IFAR is about two to three times the initial aspect ratio $A_\rm{r} = R_\rm{out} / (\Delta_\rm{ice} + \Delta_\rm{abl})$ for IFAR-constrained simulations. In theoretical models~\cite{Schmitt:PP2023,Li:NF2025}, this relation is typically affected by the fuel adiabat and ablation pressure discussed below.

In the following subsections, we discuss additional properties of implosions for the optimal target designs and laser pulse shapes presented above. We also compare these results with the available theoretical models and provide fits for the DT mass, burnup fraction, and target gain. Finally, the correction of the gain obtained in 1D simulations is proposed based on the stability factor (Sec.~\ref{sec:stability}). The properties of the hot spot created during implosions are discussed in Appendix~\ref{sec:hotspot}. The assessments of the particular values of the beam spot size $s_\rm{FWHM} = 1$~mm and the DT gas density $\rho_\rm{gas} = 0.1$~mg/cm$^3$ used in the main simulations, are given in Appendices~\ref{sec:fwhm} and~\ref{sec:gasdens}, respectively.

\subsection{Fuel burnup fraction}
\label{sec:burnfract}

\begin{figure}[htb]
  \centering
  \includegraphics[width=0.95\columnwidth]{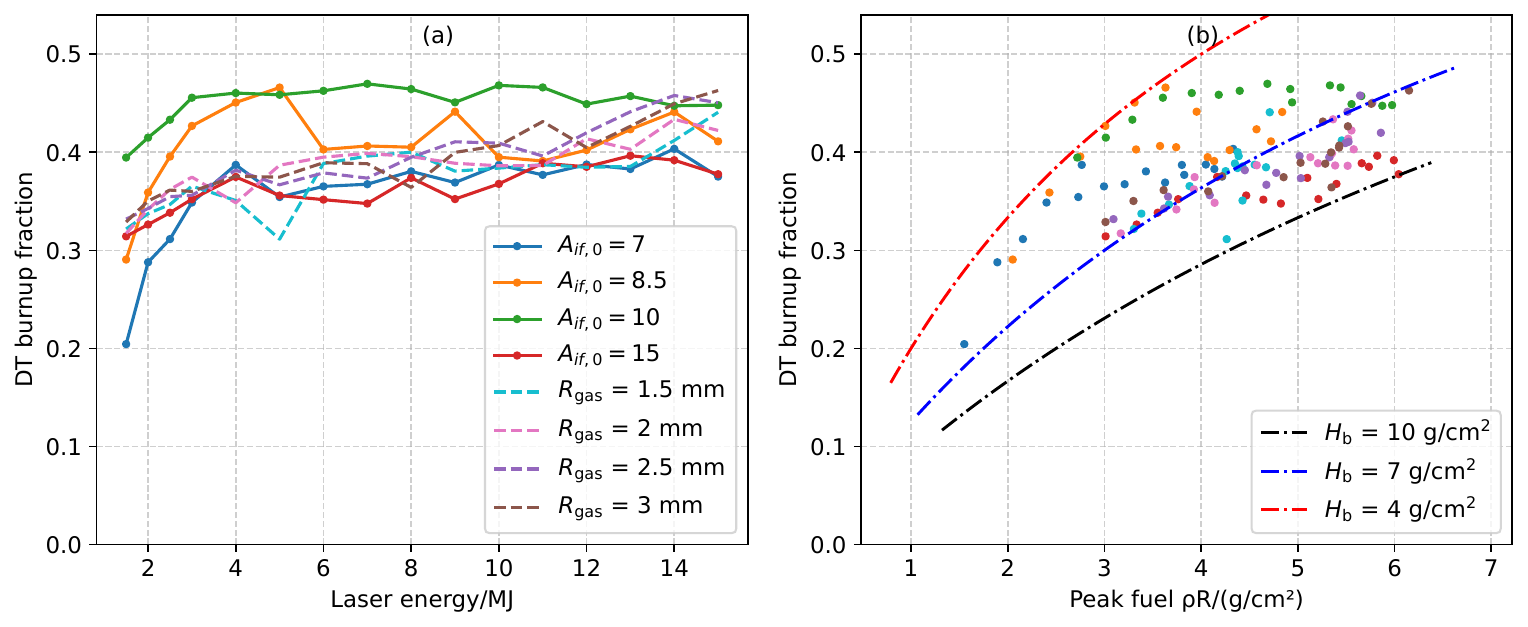}
  \caption{\label{fig:burnfract-leng}DT burnup fraction depending on (a)~the laser pulse energy, (b)~the fuel areal density at the maximum compression for the simulation data presented in Fig.~\protect\ref{fig:gain-leng}. In panel~(b), all simulation results are plotted by points of the same color as in panel~(a). The dash-dotted curves in~(b) represent the theoretical model~\protect\eqref{eq:burnfract}.}
\end{figure}

The total DT burnup fraction can be obtained as $\Phi = Y / (\varepsilon^{}_\rm{DT} m^{}_\rm{DT})$, where $\varepsilon^{}_\rm{DT} = 337.5$~GJ/g is the specific fusion energy yield for DT. This quantity is plotted depending on both the laser pulse energy and the fuel areal density in Fig.~\ref{fig:burnfract-leng}. The value of $(\rho R)_\rm{DT}$ is taken at the peak compression time $t_\rm{peak}$, defined in Appendix~\ref{sec:hotspot}.

Figure~\ref{fig:burnfract-leng}(a) shows that the burnup fraction is only marginally increasing with laser energy for $E_\rm{L} \gtrsim 3$~MJ. Thus, the growth of the target gain $G = \Phi \varepsilon^{}_\rm{DT} m^{}_\rm{DT} / E_\rm{L}$ seen in Fig.~\ref{fig:gain-leng}(b) for the limited IFAR simulations is mainly due to the increase of the DT mass $m^{}_\rm{DT}$ (see also Fig.~\ref{fig:optpar-leng}(d)). The burnup fractions for $A_\rm{if,0}=10$ are generally among the highest in Fig.~\ref{fig:burnfract-leng}(a).

In Fig.~\ref{fig:burnfract-leng}(b) the results are compared with a commonly used theoretical model~\cite{Atzeni:book2004}:
\begin{equation}\label{eq:burnfract}
  \Phi = \frac{(\rho R)_\rm{DT}}{(\rho R)_\rm{DT} + H_\rm{b}},
\end{equation}
where $H_\rm{b}$ is the burn parameter. The typical value of $H_\rm{b}$ ranges from 6 to 9~g/cm$^2$. For example, Trickey et al.~\cite{Trickey:PP2024} use $H_\rm{b} = 6.67$~g/cm$^2$ in their gain scaling for simulated LDD implosions. In Fig.~\ref{fig:burnfract-leng}(b), most simulation points lie between the curves for $H_\rm{b}=4$ and $10$~g/cm$^2$ with the average value about 6~g/cm$^2$. Thus, one constant does not describe the full dependence of $\Phi$ on $(\rho R)_\rm{DT}$.

\begin{figure}[htb]
  \centering
  \includegraphics[width=0.95\columnwidth]{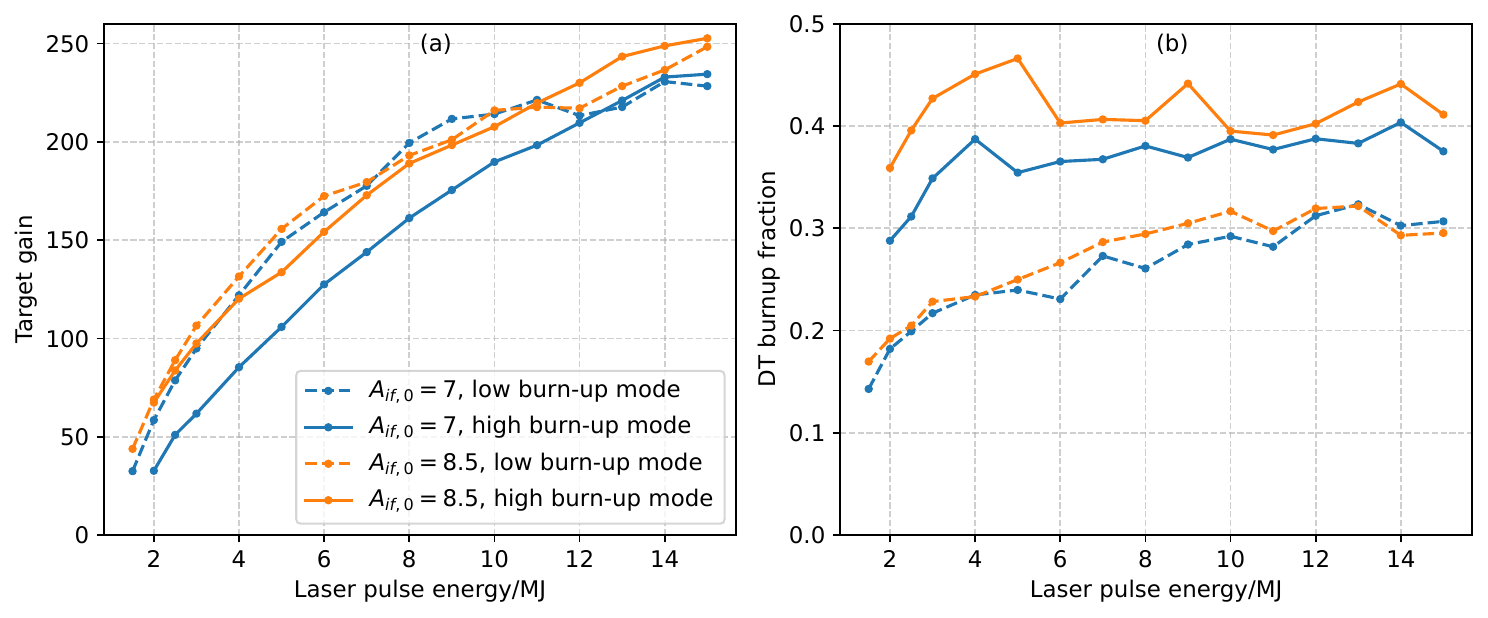}
  \caption{\label{fig:gain-burnmode}(a)~Target gain $G$ and (b)~DT burnup fraction $\Phi$ as functions of the laser pulse energy $E_\rm{L}$ for the IFAR limits $A_\rm{if,0} = 7$ and $8.5$. Solid lines correspond to the high
  burnup mode and dashed lines to the low burnup mode.}
\end{figure}

Simulations show that there are two competing peaks of the fusion yield or gain in the 7D parameter space, which we relate to ``low burnup'' and ``high burnup'' modes. The target gain and DT burnup fraction for these modes are compared in Figure~\ref{fig:gain-burnmode} for the IFAR limits of $A_\rm{if, 0} = 7$ and $8.5$. It is seen from Fig.~\ref{fig:gain-burnmode}(b) that the burnup fraction is systematically higher for the latter mode. At the same time, the low burnup mode becomes more favorable in terms of gain when the IFAR limit is tightened below $A_\rm{if, 0} \lesssim 8.5$. Figure~\ref{fig:gain-burnmode}(a) shows that for $A_\rm{if, 0} = 8.5$, the gain for both modes is roughly the same, while for $A_\rm{if, 0} = 7$, it is around 10~\% higher for the low burnup mode. High fluctuations of the burnup fraction for $A_\rm{if, 0} = 8.5$ also indicate the presence of multiple minima of the objective function in this case and switching between alternative solutions during optimization.

\begin{figure}[htb]
  \centering
  \includegraphics[width=\columnwidth]{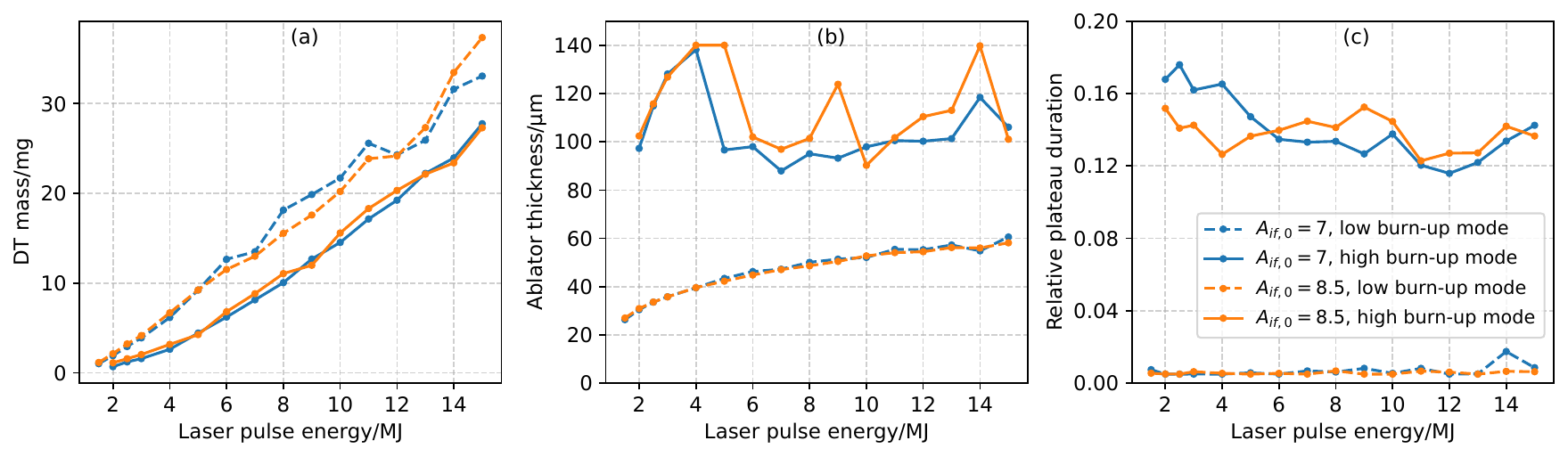}
  \caption{\label{fig:optpar-burnmode}Optimal parameters for the low and high burnup modes presented in
  Fig.~\protect\ref{fig:gain-burnmode} as functions of the laser pulse energy:
  (a)~DT mass $m^{}_\rm{DT}$,
  (b)~ablator thickness $\Delta_\rm{abl}$, and
  (c)~plateau fraction.}
\end{figure}

\begin{figure}[htb]
  \centering
  \includegraphics[width=0.95\columnwidth]{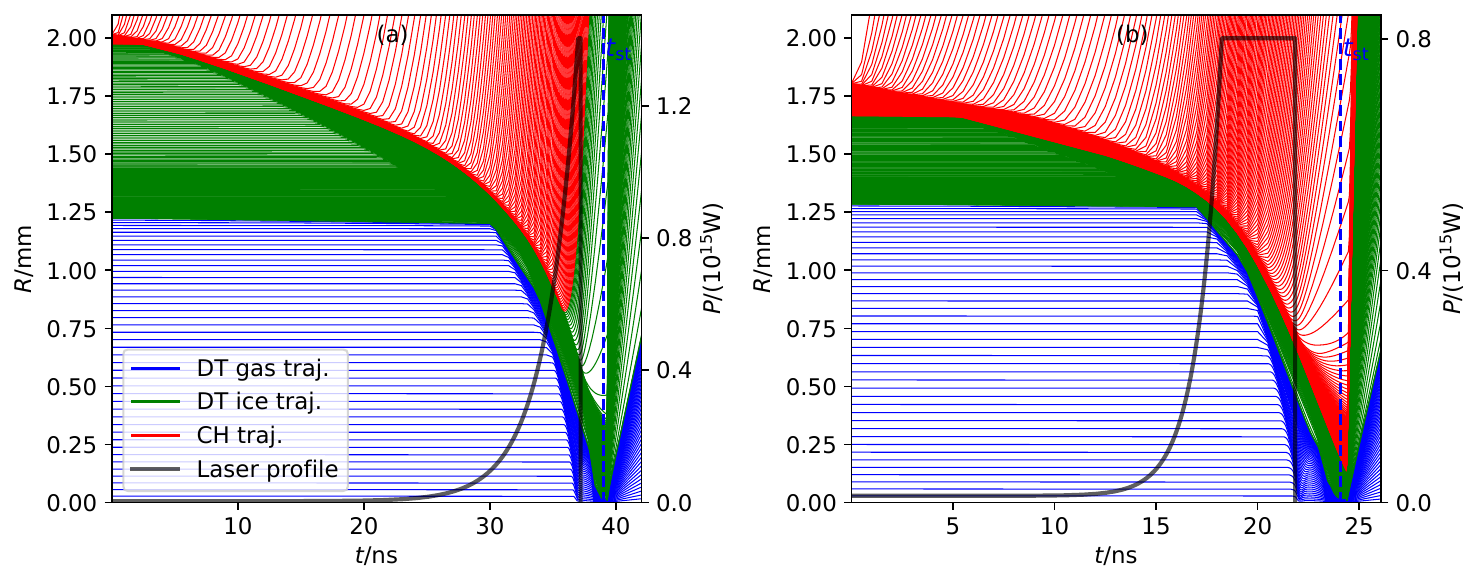}
  \caption{\label{fig:impldiag-burnmode}Example implosion diagrams for (a)~low and (b)~high burnup modes. The temporal profiles of the total laser power are shown by gray lines (right axis). Vertical dashed lines mark the stagnation times. In both cases, the input laser energy is $E_\rm{L} = 4$~MJ and the IFAR limit is $A_\rm{if,0} = 7$ (blue lines in Fig.~\protect\ref{fig:gain-burnmode}).}
\end{figure}

The values of the optimal parameters (Fig.~\ref{fig:optpar-burnmode}) and the implosion diagrams (Fig.~\ref{fig:impldiag-burnmode}) reveal the difference between the two modes. In the low-burnup mode, the DT mass is significantly higher (Fig.~\ref{fig:optpar-burnmode}(a)), while the ablator is thinner (Fig.~\ref{fig:optpar-burnmode}(b)). The implosion diagram in Fig.~\ref{fig:impldiag-burnmode}(a) clearly indicates that a part of the compressed DT is ablated, while in the high-burnup example (Fig.~\ref{fig:impldiag-burnmode}(b)), the CH ablator is always retained at stagnation.

As the density of DT ice $\rho_\rm{ice}$ is four times lower than the density of the plastic ablator $\rho_\rm{abl}$, replacing a part of CH with DT ice increases the shell thickness for the same total mass and decreases the IFAR parameter. The same effect can be achieved by introducing another layer of a low-density ablator, such as the CH foam or DT-wetted foam. This effect, however, would depend on the definitions of IFAR and the objective function (Sec.~\ref{sec:optpar}). The performance of lower-density layers in multidimensional implosions also remains to be assessed.

Notably, the optimal pulse shape also changes between the two modes. Figures~\ref{fig:optpar-burnmode}(c) and~\ref{fig:impldiag-burnmode}(a) show a very short plateau of the low-burnup mode, which resembles profiles used for shock ignition.

In Figs.~\ref{fig:gain-leng} and~\ref{fig:optpar-leng}, as well as in the following subsections, we consider only the results for the high-burnup mode. This mode is selected during optimization by imposing sufficiently high lower bounds on the ablator thickness and the laser pulse plateau fraction.

\subsection{Comparison with scaling models for the ablation pressure and target gain}
\label{sec:intensity}

\begin{figure}[htb]
  \centering
  \includegraphics[width=0.95\columnwidth]{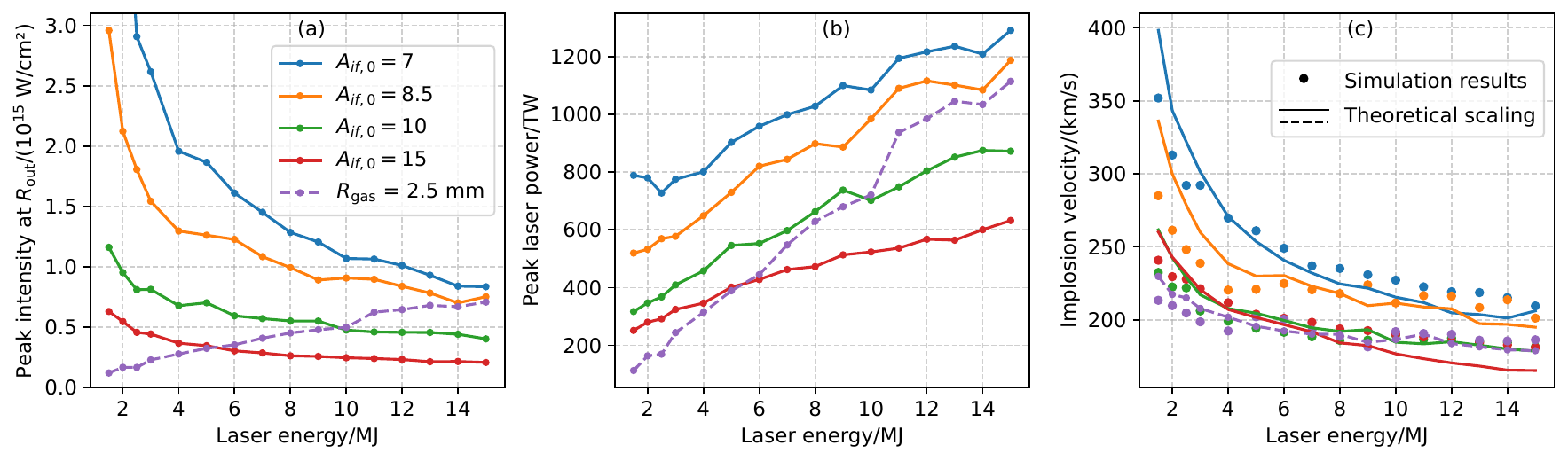}
  \caption{\label{fig:intensity-leng}
    (a)~Maximum laser intensity at the outer radius $I_\rm{out}$,
    (b)~peak laser power $P_\rm{max}$, and
    (c)~implosion velocity $v_\rm{imp}$
    depending on the laser pulse energy $E_\rm{L}$ for different IFAR limits and a fixed gas cavity radius.	In~(a) and~(b), dots and connecting lines are simulation results. In~(c), dots of the same color are simulation results, while lines represent a theoretical model~\cite{Trickey:PP2024}.}
\end{figure}

\begin{figure}[htb]
  \centering
  \includegraphics[width=0.95\columnwidth]{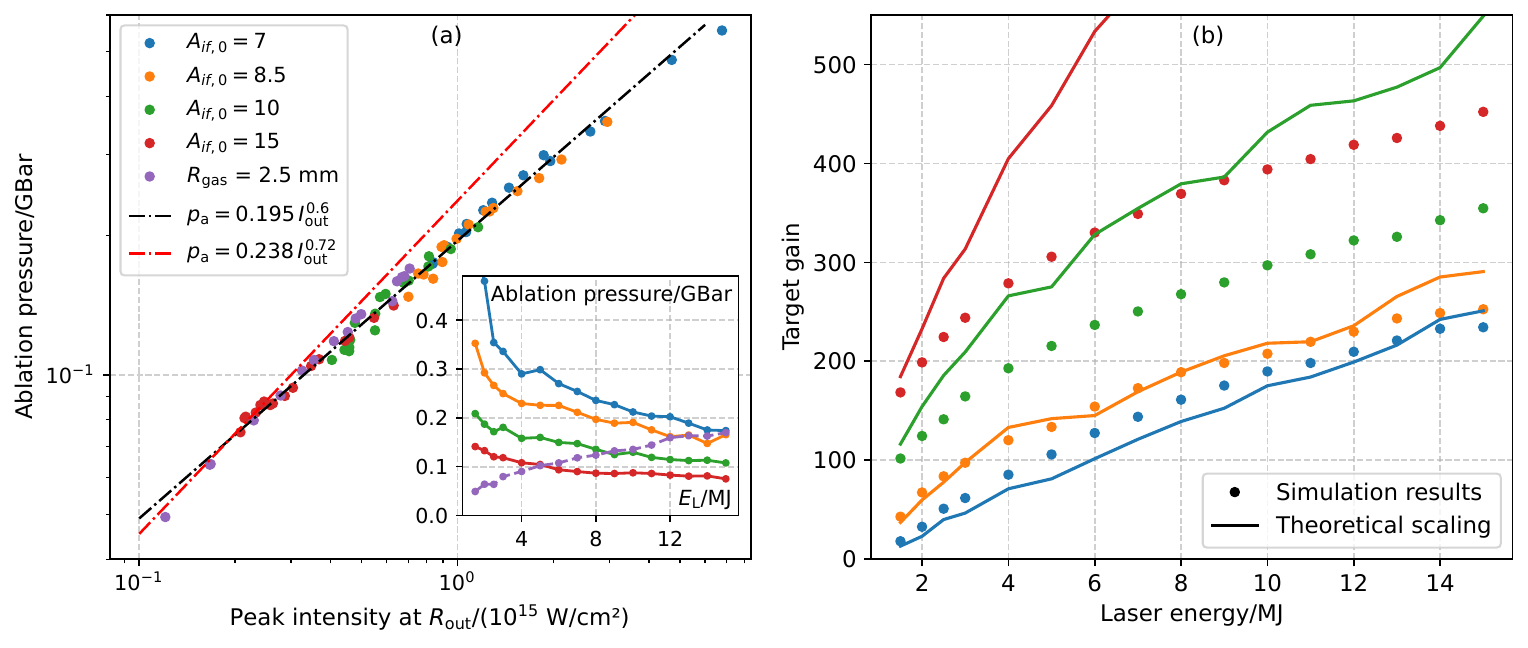}
  \caption{\label{fig:ablpres-iout}(a)~Ablation pressure $p_\rm{a}$ depending on the maximum laser intensity $I_\rm{out}$. Dots are simulation results, black dash-dotted line is the power fit for these data, and red dash-dotted line is the model~\cite{Trickey:PP2024}. Inset in~(a) shows the dependence of the ablation pressure on the laser pulse energy for different IFAR limits. (b)~Comparison of the target gain obtained in simulations (dots) with the prediction of the theoretical model~\protect\eqref{eq:gainTr24}. Colors of dots on both plots correspond to Figs.~\protect\ref{fig:intensity-leng} and~\protect\ref{fig:gain-leng}.}
\end{figure}

Available scaling models~\cite{Zhou:PP2007,Atzeni:NJP2013,Goncharov:PP2014,Trickey:PP2024} characterize LDD implosions in terms of laser intensity, ablation pressure, implosion velocity, etc. The dependencies of these quantities on the laser energy for optimal target designs presented in Sec.~\ref{sec:optpar-leng} are shown in Fig.~\ref{fig:intensity-leng} and Fig.~\ref{fig:ablpres-iout}(a).

The maximum laser intensity at the outer radius (Fig.~\ref{fig:intensity-leng}(a)) is defined as $I_\rm{out} = P_\rm{max} / (4\pi R_\rm{out}^2)$, where $P_\rm{max}$ is the peak laser power (Fig.~\ref{fig:intensity-leng}(b)). For the IFAR-penalized designs, $I_\rm{out}$ generally decreases with $E_\rm{L}$ because the capsule surface area increases faster than $P_\rm{max}$ (see also Figs.~\ref{fig:optpar-leng}(a)--(c)). Comparing the results for different IFAR limits, one can notice that implosions of the targets with lower $A_\rm{if,0}$ require more laser power, while the corresponding outer radius is smaller. Both trends lead to a significant increase of $I_\rm{out}$ as the IFAR threshold decreases. This trend correlates with earlier numerical studies and theoretical scaling models (see, e.g., Sec.~V and Fig.~10 in Trickey et al.~\cite{Trickey:PP2024}), where higher IFAR values are associated with a higher target gain and lower intensity.

We define the implosion velocity $v_\rm{imp}$ as the maximum of the mass-averaged inward radial velocity of the shell over the time interval $0 < t < t_\rm{st}$. At each time moment, the shell is defined as the layer between the radii where the density falls to $1/e$ of its peak value. As expected~\cite{Atzeni:NJP2013,Campbell:PTRSA2021}, laser capsules can reach the hot-spot ignition at a lower implosion velocity when the additional laser energy is used to heat a larger hot spot (Fig.~\ref{fig:intensity-leng}(c)). The dependence of $v_\rm{imp}$ on the IFAR limit is not so simple as it depends also on the fuel adiabat and ablation pressure. In the presented cases, the minimal value of $v_\rm{imp}$ is achieved for $A_\rm{if,0}=10$. Lines in Fig.~\ref{fig:intensity-leng}(c) correspond to the theoretical model proposed by Trickey et al.~\cite{Trickey:PP2024} (see Eq.~(30) in that paper).

The ablation pressure $p_\rm{a}$ as defined in Appendix~\ref{sec:ifar} is presented in Fig.~\ref{fig:ablpres-iout}(a) depending on the laser intensity $I_\rm{out}$. The power law $p_\rm{a}[\rm{GBar}] = 0.195\, (I_\rm{out}[10^{15}\:\rm{W/cm}^2])^{0.6}$ that fits these data is rather close to the expression $p_\rm{a} = 0.238\, I_\rm{out}^{0.72}$ suggested by Trickey et al.~\cite{Trickey:PP2024}  (in the same units; see Eq.~(14) in that paper) obtained for the wavelength $\lambda = 351$~nm with no zooming. While the fit coefficients are not expected to be in a good agreement because of differences in the wavelength, beam spot size, and other simulation parameters, both data sets show a well defined power-law dependence over the intensity range considered. In addition, the inset in Fig.~\ref{fig:ablpres-iout}(a) shows that the ablation pressure decreases with the increase of $E_\rm{L}$ or with the increase of IFAR.

The obtained values of $I_\rm{out}$, $v_\rm{imp}$, $p_\rm{a}$, fuel adiabat $\alpha$, and $E_\rm{L}$ can be also used in the scaling model for the target gain suggested by Trickey et al.~\cite{Trickey:PP2024} (see Eq.~(36) in that paper):
\begin{equation}\label{eq:gainTr24}
  G_\rm{model} = 1.25\,
    \frac{340 E_\rm{L}^{0.33} p_\rm{a}^{0.83}
    I_\rm{out}^{-1.33} \alpha^{-0.36}}
    {1.85 E_\rm{L}^{0.33} p_\rm{a}^{0.41}
    I_\rm{out}^{-0.33} \alpha^{-0.54} v_\rm{imp}^{0.15} + 6.67}\,
    \frac{1}{v_\rm{imp}^{1.07}}\, .
\end{equation}
The numerical inputs here are expressed in units of 1~MJ for $E_\rm{L}$, 100~Mbar for $p_\rm{a}$, $10^{15}$~W/cm$^2$ for $I_\rm{out}$, and 300~km/s for $v_\rm{imp}$. The factor $1.25$ converts the energy of neutrons to the total fusion energy.

Figure~\ref{fig:ablpres-iout}(b) compares the trends of $G_\rm{model}$ and the simulated gain (the simulation results are the same as in Fig.~\ref{fig:gain-leng}(b)). It should be noted that the model in Eq.~\eqref{eq:gainTr24} was calibrated at $\lambda=351$~nm and relies on the constant value of $H_\rm{b}=6.67$~g/cm$^2$ in Eq.~\eqref{eq:burnfract}, while the present simulations use $\lambda=515$~nm and reveal a large spread of the $H_\rm{b}$ parameter (Fig.~\ref{fig:burnfract-leng}). Moreover, there are minor differences in the definitions of $v_\rm{imp}$, $p_\rm{a}$, and $\alpha$. Nevertheless, the results for gain are in reasonable agreement for $A_\rm{if,0} \le 8.5$, but diverge significantly for $A_\rm{if,0} \ge 10$ and $E_\rm{L} > 3$~MJ.

In the next subsection, simple fits are proposed for the DT mass and burnup fraction obtained in the present simulations. Development of an improved semi-empirical model similar to~\eqref{eq:gainTr24} that describes the current results is a subject of future work.

\subsection{Fitting of the target gain}
\label{sec:fit}

The simulation results suggest that for limited IFAR, an optimal DT mass increases as a quadratic function of $E_\rm{L}$ (Fig.~\ref{fig:optpar-leng}(d)), while the burnup fraction remains nearly independent of the laser energy starting from 3~MJ (Fig.~\ref{fig:burnfract-leng}(a)). Thus, we fit these results using four parameters for each value of $A_\rm{if,0}$:
\begin{equation}\label{eq:fitphi}
  m^{}_\rm{DT}(E^{}_\rm{L}) = \max( A E_\rm{L}^2 + B E^{}_\rm{L} + C,\, 0 ), \qquad
  \Phi(E_\rm{L}) = \Phi_0.
\end{equation}
Then the fusion yield and target gain can be calculated as
\begin{equation}\label{eq:fitgain}
  Y(E_\rm{L}) = \Phi(E_\rm{L}) \varepsilon^{}_\rm{DT} m^{}_\rm{DT}(E_\rm{L}), \qquad
  G(E_\rm{L}) = Y(E_\rm{L}) / E_\rm{L}.
\end{equation}

\begin{figure}[htb]
  \centering
  \includegraphics[width=\columnwidth]{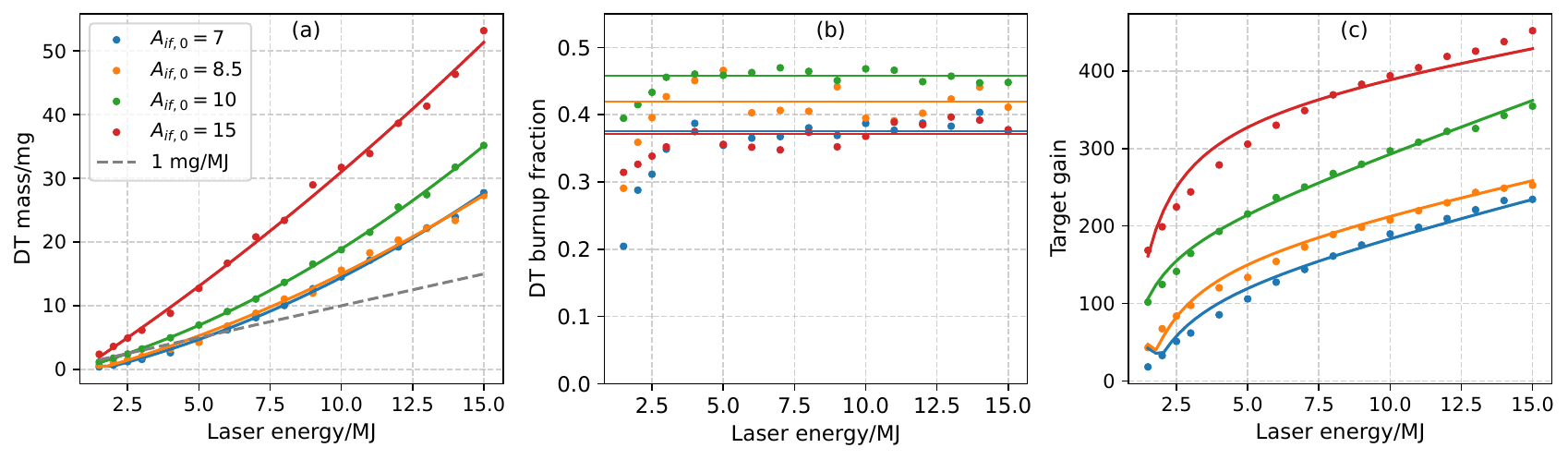}
  \caption{\label{fig:fit-original}\
    (a)~Fuel mass,
    (b)~burnup fraction, and
    (c)~target gain
    depending on the laser pulse energy $E_\rm{L}$ (dots) along with the fitting curves~\protect\eqref{eq:fitphi}--\protect\eqref{eq:fitgain} at different IFAR limits. Dots and lines of the same color correspond to the same value of $A_\rm{if,0}$. Dashed line in panel~(a) represents $m^{}_\rm{DT}/E_\rm{L} = 1$~mg/MJ.}
\end{figure}

We calculate the mean burnup fraction $\Phi_0$ for $E_\rm{L} \ge 3$~MJ and fit the fuel mass for the entire pulse energy range $1.5 \le E_\rm{L} \le 15$~MJ. The fitted parameters are presented in Table~\ref{tab:fit}, and the corresponding fit functions are plotted in Fig.~\ref{fig:fit-original} by lines. Simulation results shown by dots in three subplots of this figure are the same as in Figs.~\ref{fig:optpar-leng}(d), \ref{fig:burnfract-leng}(a), and ~\ref{fig:gain-leng}(b), respectively. The quantities $\Phi_1$ and $\Phi_1^{*}$ are explained in Sec.~\ref{sec:stability} below. As seen from the figure, the proposed approximation works well for $A_\rm{if,0} \le 10$, with larger deviations for $A_\rm{if,0}=15$.

\begin{table}[htb]
  \caption{\label{tab:fit}Fitted parameters for the fuel mass and the burnup fraction at different IFAR limits.}
  \begin{ruledtabular}
    \begin{tabular}{lrrrrrr}
    \hline
    IFAR limit & $A$, mg/MJ$^2$ & $B$, mg/MJ & $C$, mg & $\Phi_0$ & $\Phi_1$ & $\Phi_1^{*}$ \\
    \hline
    $A_\rm{if,0} = 7$   & 0.070 & 0.899 & -1.545 &      0.376 &      0.240 &        0.364 \\
    $A_\rm{if,0} = 8.5$ & 0.054 & 1.127 & -1.699 &      0.420 &      0.193 &        0.367 \\
    $A_\rm{if,0} = 10$  & 0.084 & 1.140 & -0.868 &      0.458 &      0.125 &        0.327 \\
    $A_\rm{if,0} = 15$  & 0.048 & 2.871 & -2.483 &      0.371 &      0.065 &        0.200 \\
     \hline
    \end{tabular}
  \end{ruledtabular}
\end{table}

Notably, linear approximations for the fuel mass give $m^{}_\rm{DT}/E_\rm{L} \approx 0.5$--$2.0$~mg/MJ for $E_\rm{L} \le 3$~MJ, which in general agrees with earlier assessments~\cite{Belkov:PPCF2019}. At larger energies the optimal fuel mass grows faster: the dashed line in Fig.~\ref{fig:fit-original}(a), drawn at $m^{}_\rm{DT}/E_\rm{L} = 1$~mg/MJ, lies below most of the data for $E_\rm{L} > 6$~MJ.

\subsection{Stability factor and correction of the target gain}
\label{sec:stability}

As noted before, the main drawback of 1D spherical simulations of implosion is the inability to capture plasma instabilities, which can significantly reduce the gain or even prevent ignition. To evaluate these effects, a statistical model was proposed that predicts the results of real implosions from 1D hydrodynamic simulation~\cite{Gopalaswamy:N2019,Gopalaswamy:PRR2025,Lees:PP2025,Ceurvorst:PP2025}. The yield-over-clean (YOC) approach fits the ratio of measured OMEGA neutron yields to the corresponding 1D LILAC code predictions. In this model, the implosion stability is characterized by several parameters. The main one of them is the stability factor~\cite{Goncharov:PP2014}
\begin{equation}\label{eq:stability-factor}
S = \bigg( \frac{\alpha}{3} \bigg)^{1.1} \bigg( \frac{A_\rm{if}}{20} \bigg)^{-1},
\end{equation}
where the in-flight aspect ratio $A_\rm{if}$ and the mass-averaged fuel adiabat $\alpha$ are defined in Appendix~\ref{sec:ifar}. Ceurvorst et al.~\cite{Ceurvorst:PP2025} used the same definition with $\alpha$ being the minimum fuel adiabat, while Lees et al.~\cite{Lees:PP2025} used the alternative definition $S_\rm{Lees} = (\alpha/5)^{1.3}/(A_\rm{if}/47)$. In all cases smaller values of $S$ indicate greater susceptibility to hydrodynamic instabilities.

\begin{figure}[htb]
  \centering
  \includegraphics[width=0.45\columnwidth]{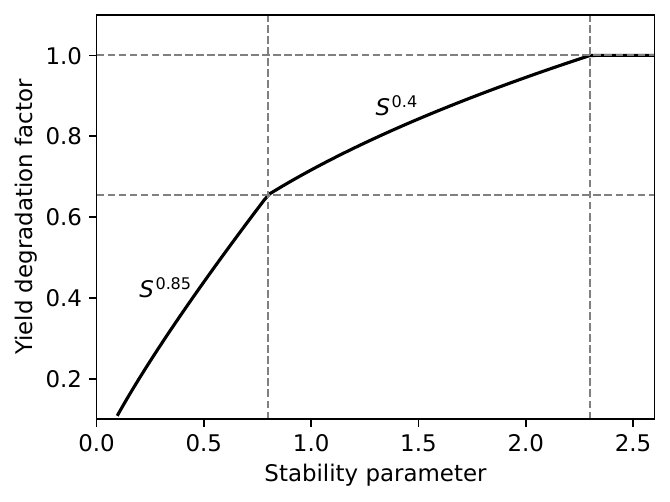}
  \caption{\label{fig:yield-degradation}
  The yield degradation factor depending on the stability factor $S$, see Eq.~\protect\eqref{eq:yield-degradation}.}
\end{figure}

Although the above-mentioned statistical model was trained particularly for the LILAC simulation and the OMEGA laser  experiments, it can be used to roughly estimate the influence of the stability parameters on the gain in the present study. We retain only the $S$ dependence of the published YOC model~\cite{Ceurvorst:PP2025}, adopting its fitted exponents and thresholds $S_1 = 0.8$ and $S_2 = 2.3$. Joining the branches continuously at $S_1$ and $S_2$ and normalizing the stable branch $S \geq S_2$ to unity gives (see also Fig.~\ref{fig:yield-degradation})
\begin{equation}\label{eq:yield-degradation}
  \rm{YOC}(S) =
  \begin{cases}
    (S_1/S_2)^{0.4}(S/S_1)^{0.85}, & 0 \leq S < S_1, \\
    (S/S_2)^{0.4}, & S_1 \leq S < S_2, \\
    1, & S \geq S_2.
  \end{cases}
\end{equation}

\begin{figure}[htb]
  \centering
  \includegraphics[width=0.85\columnwidth]{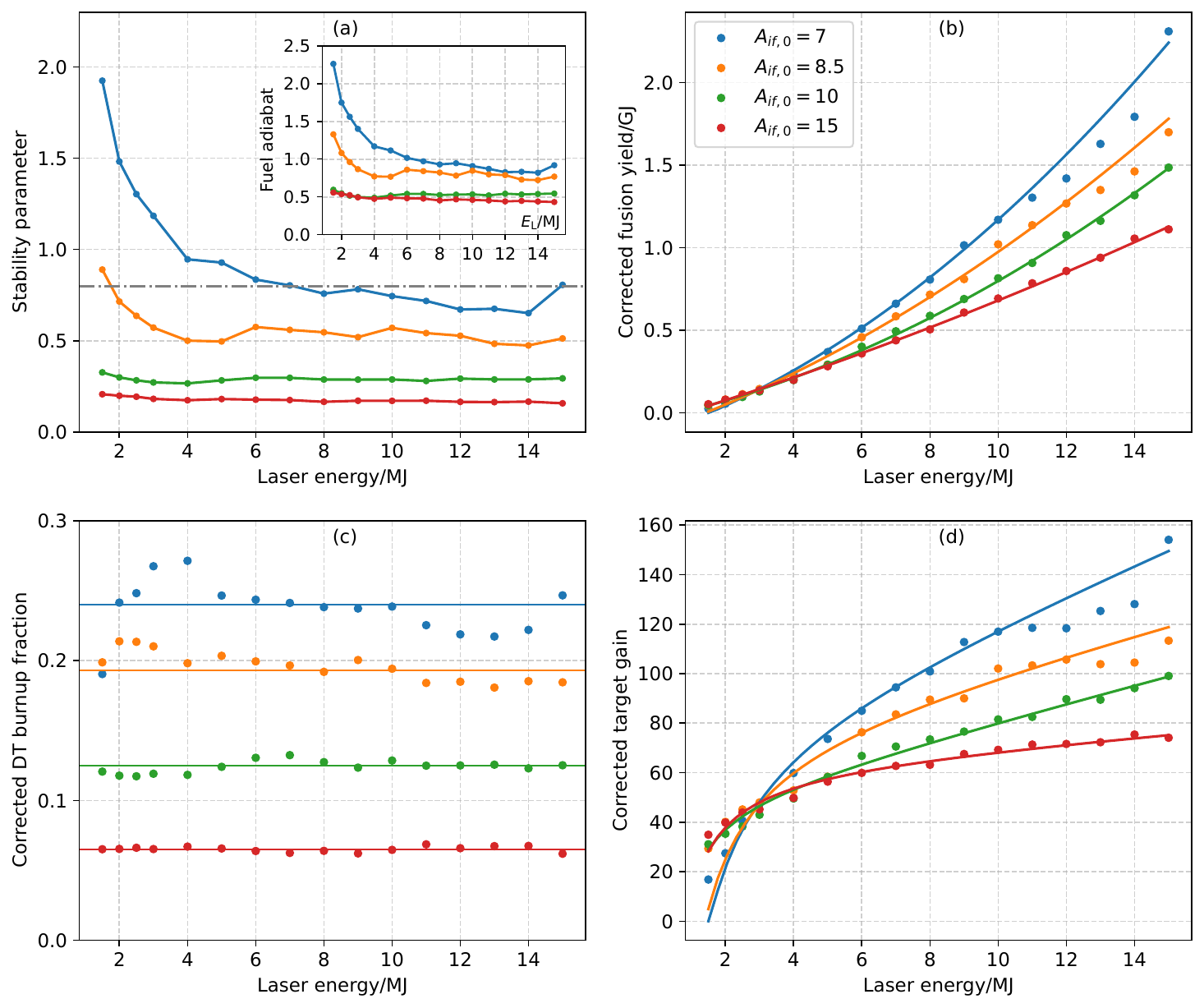}
  \caption{\label{fig:corgain-leng0}\
  (a)~Stability parameter $S(A_\rm{if}, \alpha)$,
  (b)~corrected fusion yield,
  (c)~corrected burnup fraction, and
  (d)~corrected target gain
  depending on the laser pulse energy $E_\rm{L}$ (dots) for different IFAR limits. Inset in~(a) shows the fuel adiabat $\alpha$.
  Lines in panels (b), (c), and (d) are the fits~\protect\eqref{eq:fitphi}--\protect\eqref{eq:fitgain} for the corresponding values of $A_\rm{if,0}$.}
\end{figure}

The corrected fusion yield, burnup fraction, and target gain
\begin{equation}\label{eq:corrected-gain}
  Y_\rm{cor} = Y\cdot\rm{YOC}(S), \qquad
  \Phi_\rm{cor} = \Phi\cdot\rm{YOC}(S), \qquad
  G_\rm{cor} = Y_\rm{cor}/E_\rm{L}
\end{equation}
are plotted in Fig.~\ref{fig:corgain-leng0} for the simulation results discussed in Sec.~\ref{sec:optpar-leng} along with the stability parameter $S$ and the fuel adiabat $\alpha$. The mean value of the corrected burnup fraction $\Phi_\rm{cor}$ for  $E_\rm{L} \ge 3$~MJ is reported in Table~\ref{tab:fit} as $\Phi_1$. The corresponding fits~\eqref{eq:fitphi}--\eqref{eq:fitgain} are drawn in Figs.~\ref{fig:corgain-leng0}(b)--(d) by lines.

In contrast to Fig.~\ref{fig:gain-leng}(b), simulations with the lowest IFAR limit $A_\rm{if,0} = 7$ provide the best result for the corrected gain at $E_\rm{L} > 3$~MJ due to a higher value of $S$. The corrected fusion yield reaches about 2.3~GJ, and the corrected gain peaks at 154, about one-third of the maximum gain in the original 1D simulations.

\begin{figure}[htb]
  \centering
  \includegraphics[width=0.85\columnwidth]{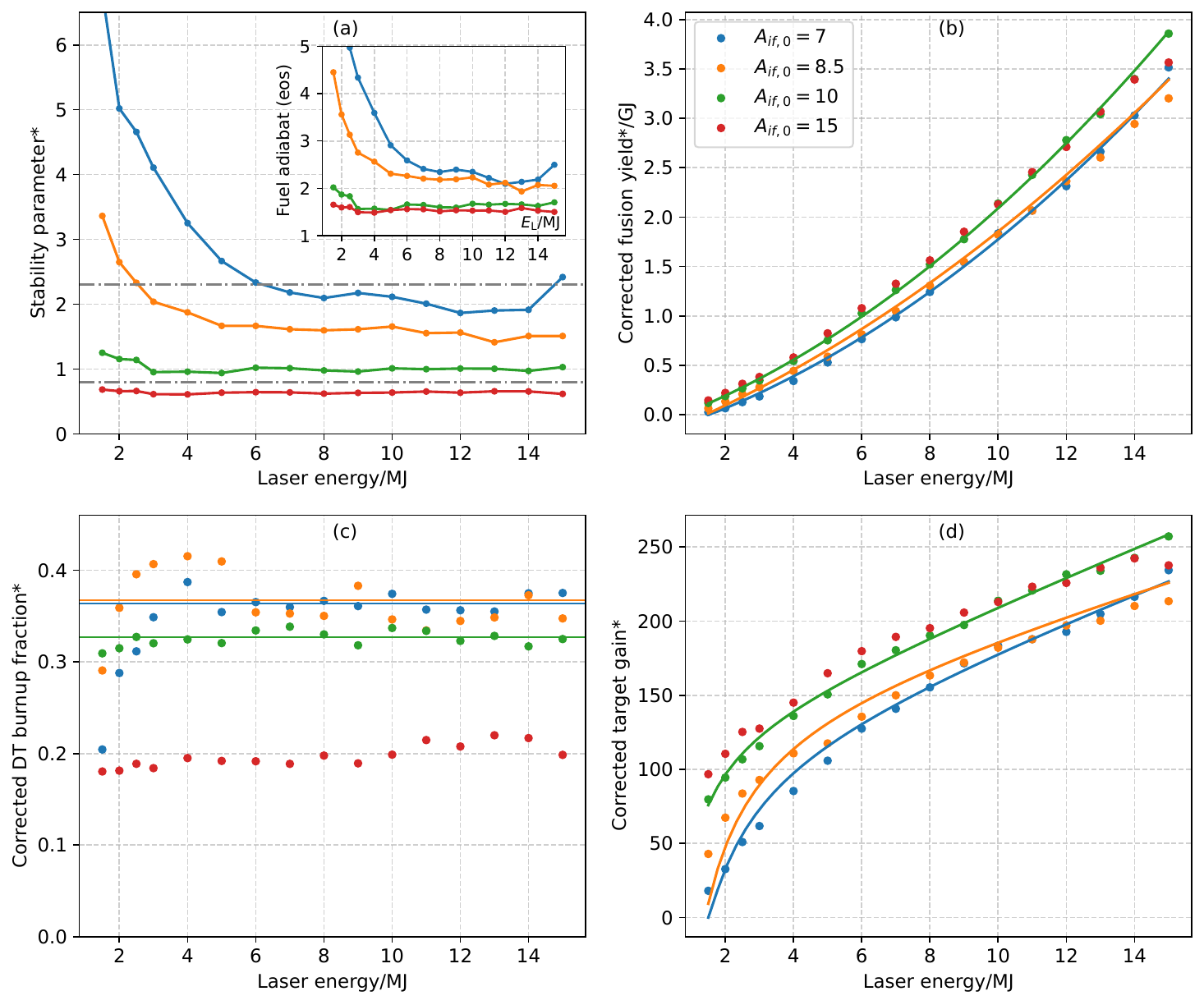}
  \caption{\label{fig:corgain-leng}Same as Fig.~\protect\ref{fig:corgain-leng0}, where the EOS-based fuel adiabat is used to calculate the stability parameter $S(A_\rm{if}, \alpha_\rm{eos})$. The gain fit function for $A_\rm{if,0} = 10$ (green line in~(d)) reads $G_\rm{cor}^{*}(E_\rm{L}) = 9.27\,E_\rm{L} + 126 - 95.8/E_\rm{L}$, where $E_\rm{L}$ is in MJ.}
\end{figure}

As the current method of the adiabat calculation provides rather low values of $\alpha$, shown in the inset in Fig.~\ref{fig:corgain-leng0}(a), we also report results for $\alpha_\rm{eos}$, which uses the zero-temperature electron pressure from the EOS as the reference pressure (Appendix~\ref{sec:ifar}). The corresponding stability parameter $S^{*} = S(A_\rm{if}, \alpha_\rm{eos})$, as well as the corrected values of the yield $Y_\rm{cor}^{*}$, burnup fraction $\Phi_\rm{cor}^{*}$, and target gain $G_\rm{cor}^{*}$ are presented in Fig.~\ref{fig:corgain-leng}. 
In this case, the results for $A_\rm{if,0}$ from 7 to 10 fall in the stable ($S^{*}\geq 2.3$) or intermediate ($0.8\leq S^{*}<2.3$) regions of the adopted correction. The corrected yield and gain peak at about 3.8~GJ and 257, respectively, for $A_\rm{if,0} = 10$. The fit curves for $A_\rm{if,0} = 15$ are omitted in Fig.~\ref{fig:corgain-leng} as the fitting is less accurate in this case. The difference between the corrections shows their sensitivity to the adiabat definition. Applying an OMEGA-based correction to total fusion gain at these energies is an extrapolation that requires multidimensional validation.

\section{Evaluating optimized IFE designs against economic criteria}
\label{sec:economics}

A simple economic model of an IFE power plant presented in this section estimates the laser pulse energy required to reach a specified levelized cost of electricity (LCOE) for given laser and optics costs per joule $c_\rm{las}$ and target costs $c_\rm{target}$. The plant and cost assumptions are listed in Table~\ref{tab:temodel}. Some of these parameters correspond to projected rather than existing laser systems~\cite{Hawker:PTA2020,Schwartz:JFE2026}. The assumed second-harmonic conversion efficiency is comparable to that demonstrated at lower pulse energies~\cite{Divoky:HPLSE2023}.

\begin{table}[tbp]
  \caption{\label{tab:temodel}Default parameters and input ranges of the economic model. FTE denotes a full-time equivalent.}
  \renewcommand{\arraystretch}{0.80}
  \begin{ruledtabular}
  \begin{tabular}{lcrl}
    Parameter & Symbol & Value(s) & Unit \\
    \hline
    Gross electric power & $P_\rm{gross}$ & 1200 & MW \\
    Laser pulse energy at fundamental frequency & $E_{1\omega}$ & 5--25 & MJ \\
    Capacity utilization factor & $k_\rm{cuf}$ & 90 & \% \\
    Thermal-to-electric conversion efficiency & $\eta_\rm{el}$ & 42 & \% \\
    Second-harmonic generation efficiency & $\eta_\rm{shg}$ & 80 & \% \\
    Optical transmission efficiency & $\eta_\rm{opt}$ & 80 & \% \\
    Laser wall-plug efficiency & $\eta_\rm{las}$ & 15 & \% \\
    Base auxiliary load as a fraction of thermal power & $a_\rm{aux}$ & 2.5 & \% \\
    Cooling load as a fraction of laser electric power & $a_\rm{cool}$ & 20 & \% \\
    Power plant capital cost coefficient & $c_\rm{pp}$ & 0.5 & M\$/MW \\
    Reactor and heat exchanger capital cost coefficient & $c_\rm{he}$ & 1 & M\$/MW \\
    Base plant building cost coefficient & $c_\rm{base}$ & 0.5 & M\$/MW \\
    Decommissioning cost coefficient & $c_\rm{dec}$ & 0.25 & M\$/MW \\
    Laser and optics cost per pulse energy & $c_\rm{las}$ & 150--1000 & \$/J \\
    Laser building footprint per pulse energy & $a_\rm{las}$ & 50 & m$^2$/kJ \\
    Laser building cost per floor area & $c_\rm{bld}$ & 2000 & \$/m$^2$ \\
    Laser utilities capital cost coefficient & $c_\rm{util}$ & 7 & M\$/MW \\
    Annual waste management cost & $C_\rm{waste}$ & 70 & M\$/yr \\
    Power plant and laser utilities maintenance rate & $r_\rm{util}$ & 3 & \%/yr \\
    Reactor and heat exchanger maintenance rate & $r_\rm{he}$ & 5 & \%/yr \\
    Laser and optics maintenance rate per Hz & $r_\rm{las}$ & 3 & \%/(yr Hz) \\
    Base staffing & $N_\rm{staff,0}$ & 200 & FTE \\
    Additional staffing per pulse energy & $n_\rm{staff}$ & 20 & FTE/MJ \\
    Annual labor cost per FTE & $c_\rm{staff}$ & 0.1 & M\$/(FTE yr) \\
    Capsule fabrication cost & $c_\rm{cap}$ & 2--10 & \$/capsule \\
    DT fuel cost (onsite tritium breeding) & $c_\rm{fuel}$ & 100--800 & \$/g \\
    Annual interest rate & $\alpha_\rm{i}$ & 3 & \%/yr \\
    Interest weighting factor & $\beta_\rm{i}$ & 0.62 & --- \\
    Plant lifetime & $T_\rm{l}$ & 50 & yr \\
  \end{tabular}
  \end{ruledtabular}
\end{table}

The model uses approximations for the optimal DT fuel mass per target $m^{}_\rm{DT}(E_\rm{L})$ and the corrected target gain $G_\rm{cor}^{*}(E_\rm{L})$, as presented in Secs.~\ref{sec:fit} and~\ref{sec:stability}, respectively. We restrict ourselves to the case of $A_\rm{if,0} = 10$, with moderate gain degradation. The corresponding approximation of the corrected gain is shown in Fig.~\ref{fig:corgain-leng}(d) by the green line and described in the figure caption.

The energy $E_\rm{L}$ used in the simulations above is related to the first-harmonic laser pulse energy $E_{1\omega}$ as
\begin{equation}\label{eq:econ-target-energy}
  E_\rm{L} = E_{1\omega}\eta_\rm{shg}\eta_\rm{opt}.
\end{equation}
The corrected fusion yield per shot $Y_\rm{cor}^{*} = E_\rm{L}G_\rm{cor}^{*}$ and the required thermal power $P_\rm{th} = P_\rm{gross}/\eta_\rm{el}$ give the repetition rate $f = P_\rm{th}/Y_\rm{cor}^{*}$.

Net electric power is the gross output less the laser, base auxiliary, and cooling loads,
\begin{equation}\label{eq:econ-net-power}
  P_\rm{net} = P_\rm{gross} - P_\rm{las} - a_\rm{aux}P_\rm{th}
    - a_\rm{cool}P_\rm{las},
\end{equation}
where the electrical power required to generate the first-harmonic pulses is $P_\rm{las} = E_{1\omega} f / \eta_\rm{las}$. The annual net generation is $W_\rm{net} = P_\rm{net} t_\rm{op}$, where $t_\rm{op} = k_\rm{cuf} t_\rm{yr}$ is the annual operating time, $t_\rm{yr}$ is the year duration in hours, and $W_\rm{net}$ is in MWh.

The power plant, reactor and heat exchanger, base building, and decommissioning costs ($C_\rm{pp}$, $C_\rm{he}$, $C_\rm{base}$, and $C_\rm{dec}$) are each proportional to $P_\rm{gross}$, with the corresponding coefficients $c_x$ in Table~\ref{tab:temodel}. The laser and optics cost is $C_\rm{las} = c_\rm{las}E_{1\omega}$, and the laser utilities cost is $C_\rm{util} = c_\rm{util}P_\rm{las}$. The laser building cost $C_\rm{lb}$, total capital cost $C_\rm{ctot}$, and annual capital repayment $C_\rm{rep}$ are
\begin{align}
  & C_\rm{lb} = a_\rm{las} E_{1\omega} c_\rm{bld}, \label{eq:econ-laser-building}\\
  & C_\rm{ctot} = C_\rm{pp} + C_\rm{he} + C_\rm{base} + C_\rm{dec}
    + C_\rm{las} + C_\rm{lb} + C_\rm{util}, \label{eq:econ-capital}\\
  & C_\rm{rep} = C_\rm{ctot}\left(T_\rm{l}^{-1} + \beta_\rm{i} \alpha_\rm{i}\right). \label{eq:econ-repayment}
\end{align}

The cost per target, including capsule fabrication and fuel, is $c_\rm{target} = c_\rm{cap} + c_\rm{fuel}m^{}_\rm{DT}$, with $m^{}_\rm{DT}$ expressed in grams to match $c_\rm{fuel}$ in \$/g. The plant uses one target per shot, giving $f t_\rm{op,s}$ targets per year, where $f$ is in Hz and $t_\rm{op,s}$ is the annual operating time $t_\rm{op}$ expressed in seconds. Annual operating expenses include targets, maintenance, labor, and waste management,
\begin{align}
  & C_\rm{target} = c_\rm{target} f t_\rm{op,s},
    \label{eq:econ-target-cost}\\
  & C_\rm{maint} = r_\rm{util}(C_\rm{pp} + C_\rm{util}) + r_\rm{he}C_\rm{he}
    + r_\rm{las} f C_\rm{las}, \label{eq:econ-maintenance}\\
  & C_\rm{labor} = c_\rm{staff}\left(N_\rm{staff,0} + n_\rm{staff}E_{1\omega}\right),
    \label{eq:econ-labor}\\
  & C_\rm{op} = C_\rm{target} + C_\rm{maint} + C_\rm{labor} + C_\rm{waste}.
    \label{eq:econ-operations}
\end{align}
The LCOE in \$/MWh is then calculated as $(C_\rm{op} + C_\rm{rep})/W_\rm{net}$ .

\begin{figure}[htb]
  \centering
  \includegraphics[width=0.52\columnwidth]{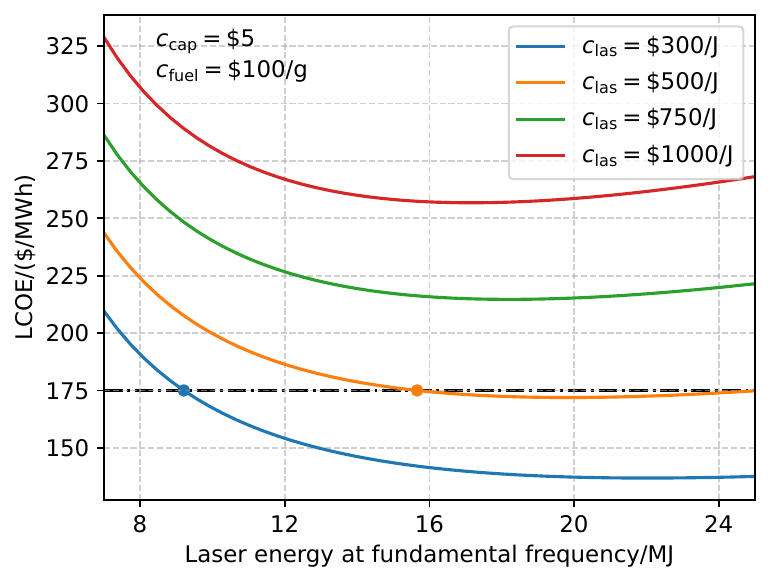}
  \caption{\label{fig:lcoe-leng}The levelized cost of electricity depending on the laser energy at fundamental frequency $E_{1\omega}$ for different costs of the laser and optics $c_\rm{las}$. Circles show the lowest pulse energies at which the curves reach \$175/MWh.}
\end{figure}

The results of such calculations are shown in Fig.~\ref{fig:lcoe-leng} depending on $E_{1\omega}$ and $c_\rm{las}$, where the capsule and fuel costs are estimated as $c_\rm{cap} = \$5$ and $c_\rm{fuel} = \$100$/g. Figure shows that for the capsule and fuel costs of $c_\rm{cap} = \$5$ and $c_\rm{fuel} = \$100$/g, the curves for $c_\rm{las} = \$300$/J and \$500/J reach the LCOE level of \$175/MWh at $E_{1\omega} = 9.2$ and 15.7~MJ, respectively (for $c_\rm{las} > \$500$/J, this level is never reached with the given $c_\rm{cap}$ and $c_\rm{fuel}$).

\begin{figure}[htb]
  \centering
  \includegraphics[width=0.84\columnwidth]{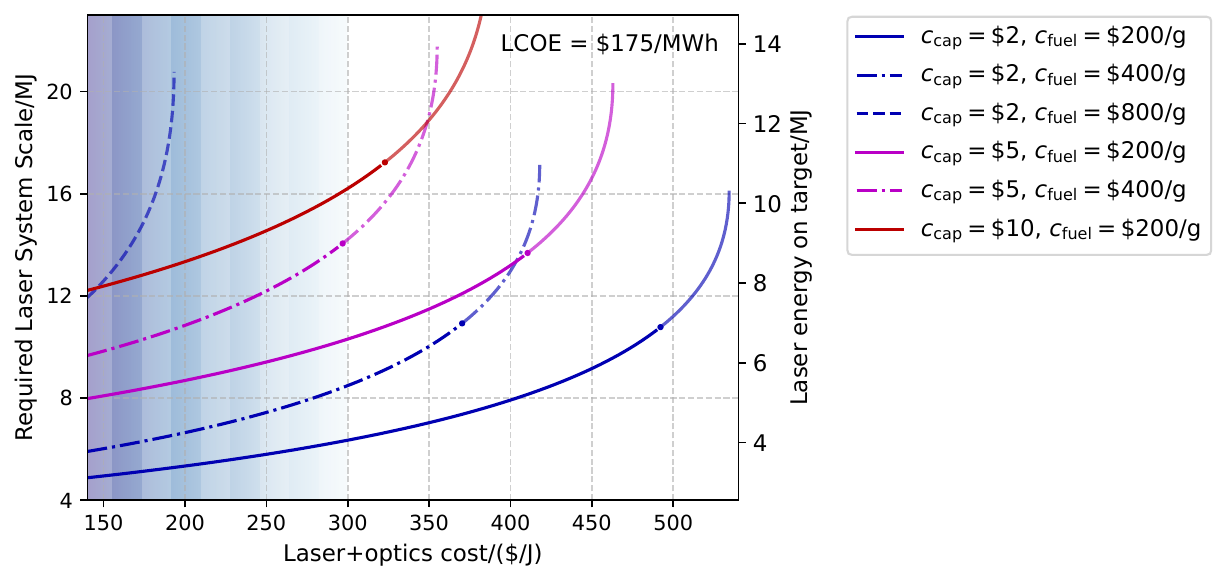}
  \caption{\label{fig:leng-lasercost}Minimum pulse energy required to reach an LCOE of \$175/MWh as a function of the laser and optics cost $c_\rm{las}$ for the capsule and fuel costs shown in the legend.
  The required laser system scale (left axis) is the fundamental-frequency pulse energy $E_{1\omega}$.
  The right axis shows the corresponding second-harmonic pulse energy delivered to the target, $E_\rm{L}$.
  Dots mark where $dE_{1\omega}/dc_\rm{las}$ reaches $1~\rm{MJ}$ per $\$20/\rm{J}$.
  The shading covers $c_\rm{las}\leq \$300/\rm{J}$.}
\end{figure}

The lowest pulse energy that reaches this benchmark for several other capsule and fuel costs is presented in Fig.~\ref{fig:leng-lasercost}. For example, with $c_\rm{las}=\$500$/J, a \$2 capsule and fuel at \$200/g meet the benchmark at $E_{1\omega} = 11.2$~MJ. Reducing $c_\rm{las}$ to \$400/J allows either a \$5 capsule at \$200/g or fuel at \$400/g with a \$2 capsule.

Table~\ref{tab:costs} lists these and two other examples, together with their fuel masses, outer target radii, fusion yields, and target gains. With capsule and fuel costs of at least \$2 and \$200/g, respectively, the model places the upper laser and optics cost at about \$540/J. The dots in Fig.~\ref{fig:leng-lasercost} show the points where increasing the laser energy becomes impractical as the laser energy grows too fast with the increase of $c_\rm{las}$.

\begin{table}[tbp]
  \caption{\label{tab:costs}Minimal laser energy and target parameters for the given costs of laser and optics, capsule, fuel, and target.}
  \renewcommand{\arraystretch}{0.80}
  \begin{ruledtabular}
  \begin{tabular}{rrrrrrrrrr}
    \hline
    $c_\rm{las}$, & $c_\rm{cap}$, & $c_\rm{fuel}$, & $c_\rm{target}$, & 
    $E_{1\omega}$, & $E_\rm{L}$, & $m^{}_\rm{DT}$, & $R_\rm{out}$, &
    $Y_\rm{cor}^*$, & $G_\rm{cor}^*$ \\
    \$/J & \$ & \$/g & \$ & MJ & MJ & mg & mm & GJ & \\
    \hline
     500 &       2 &      200 &        4.3 &         11.2 &       7.2 &   11.6 & 2.93 &   1.28 &     179 \\
     400 &       2 &      400 &        7.8 &         13.0 &       8.3 &   14.4 & 3.15 &   1.59 &     191 \\
     400 &       5 &      200 &        7.9 &         13.2 &       8.4 &   14.7 & 3.18 &   1.63 &     193 \\
     300 &       5 &      400 &       11.6 &         14.2 &       9.1 &   16.5 & 3.29 &   1.82 &     200 \\
     300 &      10 &      200 &       14.0 &         16.2 &      10.4 &   20.0 & 3.50 &   2.21 &     213 \\
    \hline
  \end{tabular}
  \end{ruledtabular}
\end{table}


\section{Conclusions}
\label{sec:conclusions}

1D radiation-hydrodynamic simulations of direct-drive implosions have been used to determine optimal target designs and laser pulse profiles that maximize the gain for the input laser pulse energies on target $E_\rm{L} = 1.5 - 15$~MJ. A proposed techno-economic model of a prospective IFE reactor showed that laser energies on target above 7 MJ (11~MJ at the fundamental frequency) are required to reach a levelized cost of electricity of \$175/MWh, under the assumptions of a laser and optics cost of \$500/J, a capsule fabrication cost of \$2 per capsule, and a DT fuel cost of \$200/g. At a fabrication cost of \$10 per capsule, the combined laser and optics cost must be \$300/J or less to reach the same electricity price.

The optimization varied three target geometry parameters and four laser pulse shape parameters. In separate scans, we fixed the initial gas cavity radius at values from 1.5 to 3~mm or applied IFAR penalty thresholds $A_\rm{if,0}$ ranging from 7 to 15. The optimized gain depended less strongly on pulse energy in the fixed-cavity scans than in the IFAR-penalized scans. At a given IFAR threshold, the optimized gain increases with pulse energy, mainly because of the increase in the optimal DT fuel mass. At $A_\rm{if,0} = 10$, the maximum simulated gain was found to be $G = 354$ at $E_\rm{L} = 15$~MJ, with a DT fuel mass of $m^{}_\rm{DT} = 35.2$~mg and a burnup fraction of $\Phi = 0.45$. Above about 3~MJ, the burnup fraction changes comparatively little. The simulated dependence of burnup fraction on fuel areal density spans a range of effective burn parameters from $H_\rm{b}=4$ to 10~g/cm$^2$.

The optimization identified two competing implosion modes. At $A_\rm{if,0}=7$, the low-burnup mode gave higher gain over much of the energy range, while at $A_\rm{if,0}=8.5$, the two modes gave similar gains. In the low-burnup mode, some of the DT fuel was ablated, and the optimal laser pulse featured a short plateau resembling pulse shapes used for shock ignition. The main results are reported for the high burnup mode, in which some of the ablator remained at stagnation in every case.

The simulation results changed little as the initial DT gas density varied from $10^{-3}$ to $10^{-1}$~mg/cm$^3$. The single-beam focal-spot diameter $s_\rm{FWHM}$ was taken from 0.5 to 3~mm to assess its effect on the gain and to estimate the number of beamlines required to illuminate the uncompressed target with an overlap factor of two. For the fixed diameter of 1~mm used in the main simulations, the estimated count was 70--550 beamlines, or 36--46 beamlines per MJ of incident laser energy (focal-spot zooming could reduce this count). The hot spot ignition criteria and the relation between the ablation pressure and the peak laser intensity were assessed using the simulation data.

In the present 1D simulations, higher IFAR limits resulted in larger target gains, whereas in multidimensional implosions, a higher IFAR can increase susceptibility to hydrodynamic instabilities. To account for these instabilities, the gain degradation factor was calculated using a yield-over-clean scaling based on measured OMEGA neutron yields and corresponding 1D LILAC predictions~\cite{Ceurvorst:PP2025}. The correction factor depends on the simulated IFAR and the fuel adiabat. For $A_\rm{if,0} = 10$, the corrected gain peaked at 257, and the mean corrected burnup fraction was 0.33, while using the EOS-based fuel adiabat definition.

The techno-economic model uses the EOS-based correction for $A_\rm{if,0}=10$. Combining the quadratic fuel-mass fit with a constant corrected burnup fraction gives $G_\rm{cor}^{*}(E_\rm{L}) = 9.27\,E_\rm{L} + 126 - 95.8/E_\rm{L}$, where $E_\rm{L}$ is in MJ. This estimate depends on a particular gain correction factor and requires multidimensional validation.

\begin{acknowledgments}
The authors thank Thomas A.\ Mehlhorn, Max Tabak, Igor Golovkin, Abutrab Aliverdiev, Mike Campbell, Dimitri Batani, Adi Patterson, Warren McKenzie, Greg Ainsworth, and Francois Ladouceur for fruitful discussions. This work was supported by ARC Linkage Grant No LP220100061 (project title: ``Towards non-thermal hydrogen-boron fusion''). Simulation were performed on the UNSW Compute Cluster Katana~\cite{Katana} and the National Computational Infrastructure (NCI Australia), an NCRIS enabled capability supported by the Australian Government.
\end{acknowledgments}

\section*{Data Availability Statement}

Most of the simulation data is provided as supplementary materials. Other data are available from the corresponding author upon reasonable request.

\appendix
\section{Calculation of IFAR, fuel adiabat, and ablation pressure}
\label{sec:ifar}

In 1D laser direct-drive simulations, IFAR and the fuel adiabat $\alpha$ serve as the main indicators of susceptibility to hydrodynamic instabilities. Following Goncharov et al.~\cite{Goncharov:PP2014}, we locate the ablation front at the radius $R_\rm{a}$ on the outer side of the shell where the mass density falls to half the peak shell density $\rho_\rm{max}$. Then IFAR and the adiabat are calculated at the time $t_\rm{ifar}$, when $R_\rm{a}$ reaches $2/3$ of the initial gas cavity radius $R_\rm{gas}$. The IFAR is calculated as
\begin{equation}
  A_\rm{if} = \frac{R_\rm{a}}{\Delta_\rm{shell}},
\end{equation}
where the shell thickness $\Delta_\rm{shell} = R_\rm{s2} - R_\rm{s1}$ is the difference between the outer and inner radii of the region with $\rho \geq \rho_\rm{abl}$.

\begin{figure}[htb]
  \centering
  \includegraphics[width=0.95\columnwidth]{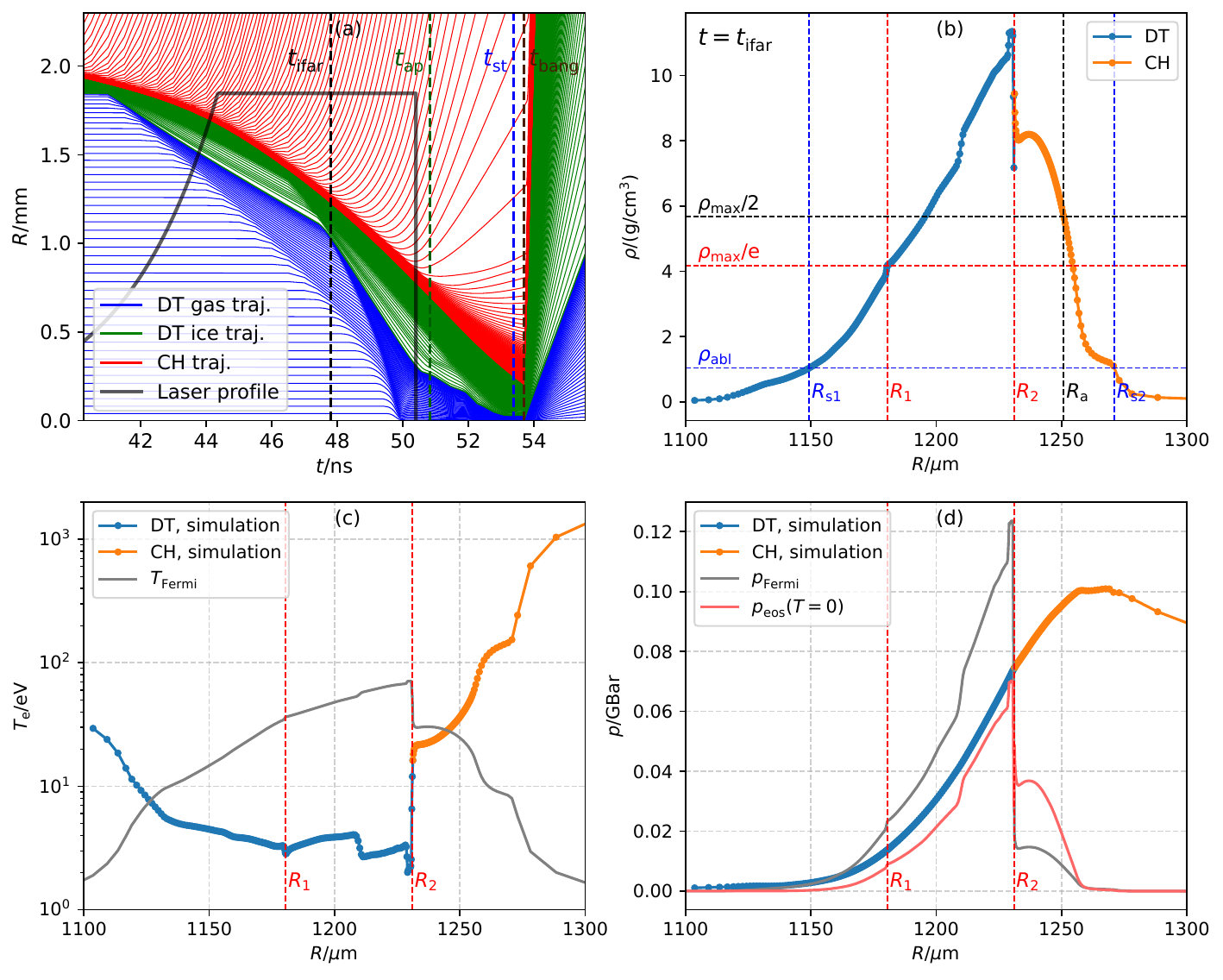}
  \caption{\label{fig:ifar-calc}(a)~Lagrangian trajectories during the late stages of an implosion driven by a 6~MJ laser pulse, with a DT fuel mass of 8.39~mg, a CH ablator mass of 7.98~mg, and an initial gas cavity radius of 1.88~mm. The gray curve shows the laser power on an arbitrary scale. The vertical dashed lines mark the times at which IFAR and ablation pressure are evaluated, $t_\rm{ifar}$ and $t_\rm{ap}$, respectively, as well as the stagnation time $t_\rm{st}$ and bang time $t_\rm{bang}$. Radial profiles of (b)~mass density, (c)~electron temperature, and (d)~total pressure are shown at $t_\rm{ifar} = 47.79$~ns.}
\end{figure}

As an example, figure~\ref{fig:ifar-calc}(a) presents an implosion diagram for the late stages of the target compression. The vertical dashed lines indicate the IFAR evaluation time $t_\rm{ifar}$, the ablation pressure evaluation time $t_\rm{ap}$ (see below), the stagnation time $t_\rm{st}$ (Appendix~\ref{sec:hotspot}), and the bang time $t_\rm{bang}$, defined as the time of maximum neutron production rate. Calculation of the ablation-front radius $R_\rm{a}$ and the inner and outer shell radii $R_\rm{s1}$ and $R_\rm{s2}$, respectively, are illustrated in Fig.~\ref{fig:ifar-calc}(b), where the radial density profile at time $t_\rm{ifar}$ is plotted.

The compression adiabat is calculated as a mass average of the ratio of the total pressure $p$ to the ideal Fermi pressure $p_\rm{Fermi}$~\cite{Herrmann:PP2001,Goncharov:PP2014,Broenner:PP2026}
\begin{equation}\label{eq:fuel-adiabat}
  \alpha = \frac{1}{m_2 - m_1}
    \int_{m_1}^{m_2} \frac{p(m)}{p_\rm{Fermi}(m)}\,\mathrm{d}m.
\end{equation}
The mass coordinates $m_1$ and $m_2$ correspond to the radii $R_1$ and $R_2$ that bound the region in the DT fuel where the density is at least $1/e$ of its peak value (excluding ablator material). Figure~\ref{fig:ifar-calc}(c) shows that the electron temperature in this region is well below the Fermi energy $T_\rm{Fermi} = (3\pi^2 n_\rm{e})^{2/3} \hbar^2 / (2 m_\rm{e})$, where $n_\rm{e} = \rho/m_\rm{i,avr}$ is the electron number density, $m_\rm{i,avr} = 2.51$~amu is the mean ion mass for DT, and $m_\rm{e}$ is the electron mass.

Figure~\ref{fig:ifar-calc}(d) compares the simulated total pressure (circles) with the ideal Fermi pressure $p_\rm{Fermi} = (2/5) n_\rm{e}\, T_\rm{Fermi} \approx 2.17\:\rm{Mbar}\, (\rho[\rm{g/cc}])^{5/3}$ (gray curve) and the zero-temperature electron pressure $p_\rm{eos}(T = 0)$ obtained from the FEOS tables (red curve). The FEOS cold curve accounts for partial ionization and plasma nonidealty effects~\cite{Faik:CPC2018}. The difference between the Fermi and EOS-based reference pressures for the fuel adiabat has also been discussed by Lindl et al.~\cite{Lindl:PP2018}. As seen from the figure, within the averaging region, the simulated pressure lies between $p_\rm{Fermi}$ and $p_\rm{eos}(T = 0)$, which leads to the adiabat value below unity ($\alpha = 0.634$ for this example). Replacing $p_\rm{Fermi}$ with $p_\rm{eos}(T=0)$ in Eq.~\eqref{eq:fuel-adiabat} gives the EOS-based adiabat $\alpha_\rm{eos} = 1.29$. In sec~\ref{sec:stability}, we report both quantities $\alpha$ and $\alpha_\rm{eos}$.

Following the sampling convention of Trickey et al.~\cite{Trickey:PP2024}, we also evaluate the characteristic ablation pressure $p_\rm{a}$ when the ablation front first crosses $R_\rm{out}/3.5$ moving inward. We denote this time by $t_\rm{ap}$ shown in Fig.~\ref{fig:ifar-calc}(a) for a sample implosion. While Trickey et al. locate the ablation front at the leading edge of the electron-temperature wave and use this reference radius as an approximate marker for the onset of shell deceleration, we use the front radius $R_\rm{a}$ discussed above in connection to the IFAR definition. Then the ablation pressure is obtained as the maximum pressure within the shell, $R_\rm{s1} < R < R_\rm{s2}$, at $t = t_\rm{ap}$. In our simulations, this definition gives slightly more stable numerical values.

\begin{figure}[htb]
  \centering
  \includegraphics[width=0.5\columnwidth]{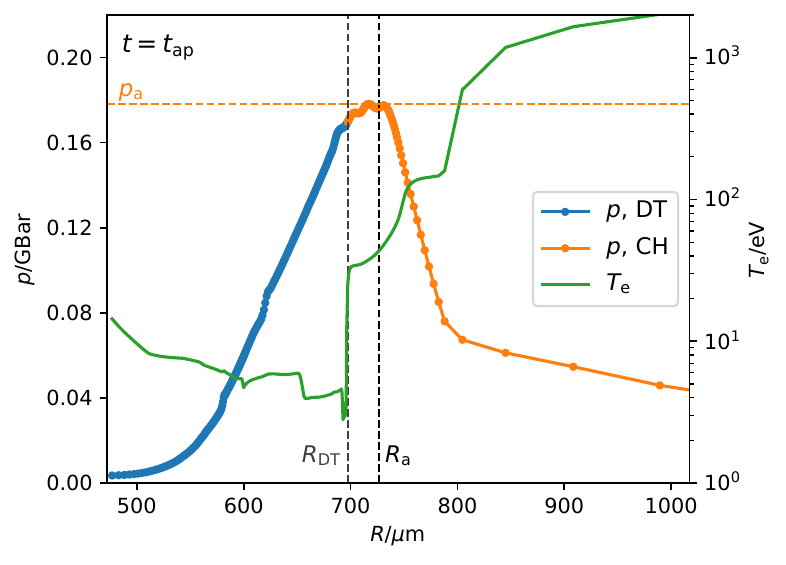}
  \caption{\label{fig:ablpres-calc}Radial profiles at time $t_\rm{ap} = 50.83$~ns for the sample implosion in Fig.~\protect\ref{fig:ifar-calc}(a). The blue and orange curves with markers show the total pressure in DT and CH, respectively (left axis). The green curve shows the electron temperature (right axis). The vertical dashed lines mark the DT--CH interface $R_\rm{DT}$ and the ablation front $R_\rm{a}$. The horizontal dashed line marks the resulting ablation pressure.}
\end{figure}

In a sample radial profile in Fig.~\ref{fig:ablpres-calc}, related to the time moment $t = t_\rm{ap}$ in the implosion diagram in Fig.~\protect\ref{fig:ifar-calc}(a), the ablation front $R_\rm{a}$ at $t = t_\rm{ap}$ lies near the pressure maximum. The electron temperature reaches its minimum on the DT side of the DT--CH interface, about $30~\mu\mathrm{m}$ inward of $R_\rm{a}$. The figure shows that the pressure change between these points is minor, so that both definitions provide similar results for $p_\rm{a}$ in this case.

\section{Hot spot properties and ignition criteria}
\label{sec:hotspot}

In this appendix, we evaluate the hot spot parameters in our simulations against recently published ignition criteria~\cite{Lindl:PP2026}. This evaluation requires an accurate definition of the stagnation time, which is sometimes associated with the peak compression time $t_\rm{peak}$ when the DT fuel areal density $(\rho R)_\rm{DT}(t) = \int_0^{R_\rm{DT}(t)} \rho(r,t)\,dr$ reaches its maximum~\cite{Basko:NF1998}. Here, we relate $t_\rm{peak}$ to the local maximum of $(\rho R)_\rm{DT}$ found by starting the search at the end of the laser pulse. However, our observations show that at this time, alpha particles from fusion reactions may already heat the plasma significantly, changing the hot spot parameters. Thus, we use $t_\rm{peak}$ as a reference and find a local minimum of the enclosed-mass radius using the following algorithm.

The reference hot spot mass $M_\rm{hs,ref}$ at the time $t_\rm{peak}$ is defined as a fuel mass in the central region where $T_\rm{i} \geq 3$~keV. We then follow this fixed Lagrangian mass through the simulated time history and find a local minimum of its enclosing radius $R(t;M_\rm{hs,ref})$ by searching backward from $t_\rm{peak}$. The time of that minimum defines the stagnation time $t_\rm{st}$.

The same ion-temperature threshold $T_\rm{i} \geq 3$~keV is applied at the time $t_\rm{st}$ to obtain the reported hot spot radius $R_\rm{hs}$. Note that the reference mass $M_\rm{hs,ref}$ is used only to locate stagnation; the final hot spot mass $M_\rm{hs}$ is recalculated at $t_\rm{st}$ using the 3-keV ion-temperature contour again. A similar 3-keV threshold has also been used to characterize hot spots by Hu et al.~\cite{Hu:PP2010}.

\begin{figure}[htb]
  \centering
  \includegraphics[width=0.95\columnwidth]{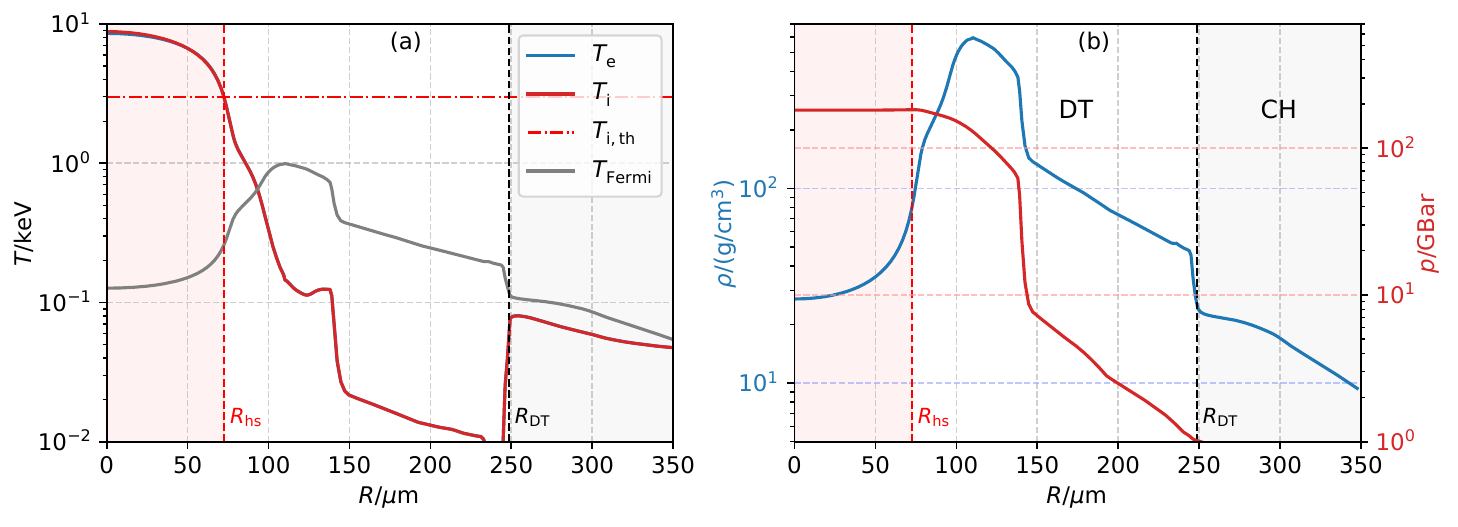}
  \caption{\label{fig:hotspot-radial}Radial profiles of
  (a)~electron, ion, and Fermi temperatures and
  (b)~mass density (left axis, blue line) and total pressure (right axis, red line)
  at $t_\rm{st}=53.38$~ns for the sample implosion shown in Fig.~\protect\ref{fig:ifar-calc}(a). The horizontal red line in (a) marks the ion-temperature threshold $T_\rm{i,th}=3$~keV. The vertical red dashed lines mark the hot spot radius $R_\rm{hs}$; the black dashed lines mark the DT--ablator interface $R_\rm{DT}$.}
\end{figure}

Figure~\ref{fig:hotspot-radial} illustrates the temperature threshold and radial profiles for the sample implosion presented in Fig.~\ref{fig:ifar-calc}. With the given definitions, the pressure is nearly uniform within the hot spot and the adjacent fuel, which is consistent with expected isobaric conditions. In much of the dense fuel layer farther out, $T_\rm{e} < T_\rm{Fermi}$, indicating electron degeneracy.

At the stagnation time $t_\rm{st}$, we calculate the hot spot volume, areal density, ion temperature, total pressure, mass, and thermal energy as
\begin{gather}
  V_\rm{hs} = \frac{4\pi}{3} R_\rm{hs}^3, \qquad
  (\rho R)_\rm{hs} = \int_0^{R_\rm{hs}} \rho(r)\,dr, \\
  T_\rm{i,hs} = \frac{1}{R_\rm{hs}} \int_0^{R_\rm{hs}}T_\rm{i}(r)\,dr, \qquad
  p_\rm{hs} = \frac{1}{V_\rm{hs}} \int_0^{R_\rm{hs}}(p_\rm{i}+p_\rm{e})\,dV, \\
  M_\rm{hs} = \int_0^{R_\rm{hs}}\rho\,dV, \qquad
  E_\rm{hs} = \frac{3}{2} p_\rm{hs}V_\rm{hs}.
\end{gather}
Note that $T_\rm{i,hs}$ is a radial average, whereas $p_\rm{hs}$ is a volume average.

\begin{figure}[htb]
  \centering
  \includegraphics[width=\columnwidth]{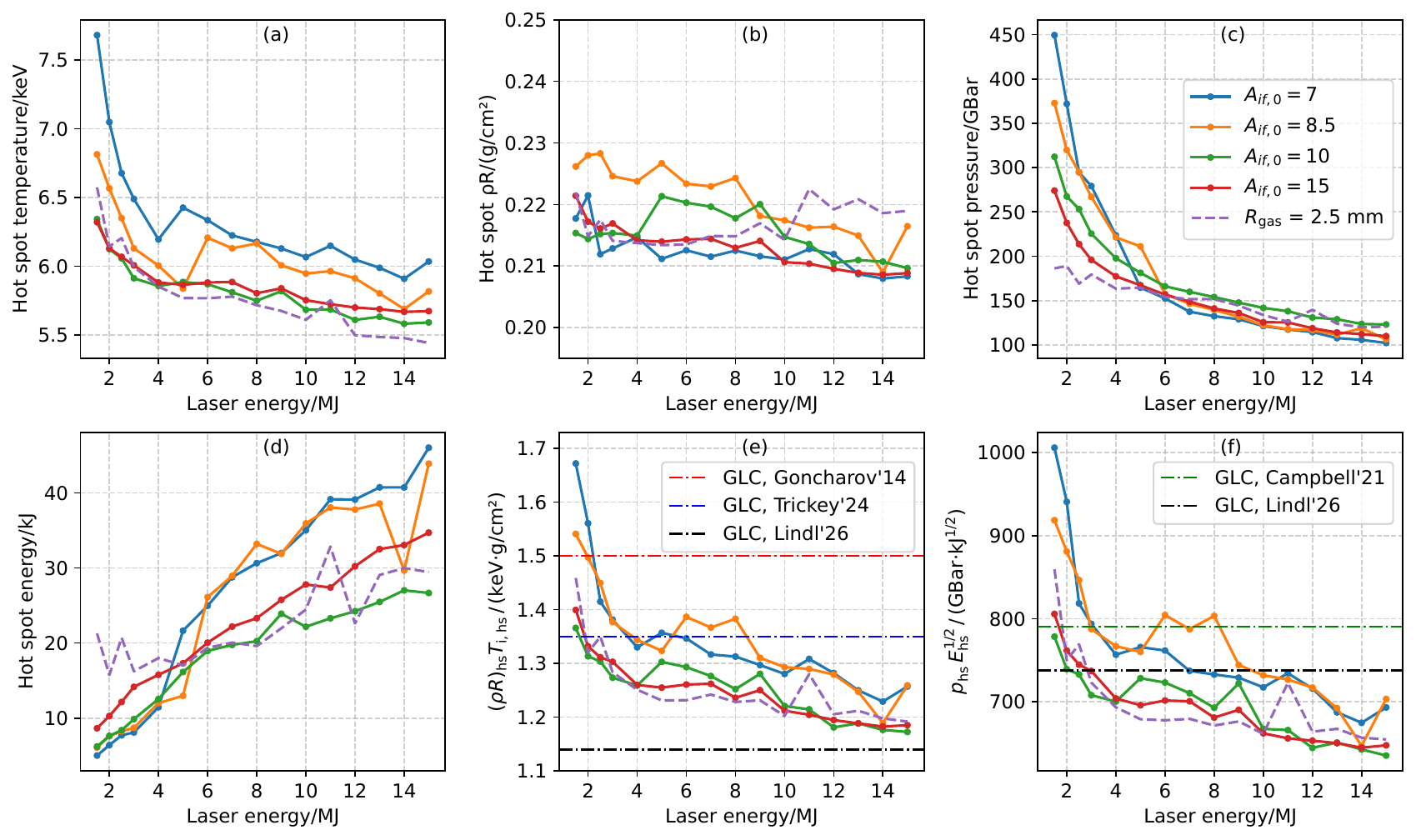}
  \caption{\label{fig:hotspot-leng}Hot spot properties and ignition criteria for the results presented in Fig.~\protect\ref{fig:gain-leng} depending on the laser pulse energy:
  (a)~radially averaged ion temperature $T_\rm{i,hs}$,
  (b)~hot spot areal density $(\rho R)_\rm{hs}$,
  (c)~volume-averaged hot spot pressure $p_\rm{hs}$,
  (d)~hot spot energy $E_\rm{hs}$, 
  (e)~ignition criterion for the areal density,
  (f)~ignition criterion for the pressure.
  The dash-dotted lines in~(e) and~(f) correspond to different estimates of the ignition criteria~\protect\cite{Campbell:PTRSA2021,Goncharov:PP2014,Trickey:PP2024,Lindl:PP2026}.}
\end{figure}

Figure~\ref{fig:hotspot-leng} shows these quantities versus laser pulse energy for the optimal designs discussed in Sec.~\ref{sec:optpar-leng}. The hot spot areal density stays near $(\rho R)_\rm{hs} \approx 0.22$~g/cm$^2$, whereas the ion temperature slightly decreases as laser energy increases. Across the IFAR-penalized cases, hot spot pressure decreases from about 270--450~Gbar at 1.5~MJ to about 100--125~Gbar at 15~MJ. Hot spot energy rises from roughly 5--9~kJ to 27--46~kJ. A stricter IFAR threshold generally gives higher temperatures. At higher laser energies, the curves for different IFAR limits draw closer together, especially in pressure.

Panels~(e) and~(f) of Fig.~\ref{fig:hotspot-leng} compare two forms of the generalized Lawson criterion (GLC) for hot spot ignition~\cite{Atzeni:book2004,Campbell:PTRSA2021,Lindl:PP2026}. Panel~(e) plots the product of the hot spot areal density and ion temperature, $(\rho R)_\rm{hs}T_\rm{i,hs}$, while panel~(f) plots the pressure--energy product $p_\rm{hs}E_\rm{hs}^{1/2}$. The plots show that the results for both criteria are very similar up to the scale.

In Fig.~\ref{fig:hotspot-leng}(e), the dash-dotted lines mark thresholds of $0.3\:\rm{g/cm^2}\cdot 5\:\rm{keV}$, $0.3\:\rm{g/cm^2}\cdot 4.5\:\rm{keV}$, and $0.3\:\rm{g/cm^2}\cdot 3.8\:\rm{keV}$ from Goncharov et al.~\cite{Goncharov:PP2014}, Trickey et al.~\cite{Trickey:PP2024}, and Lindl et al.~\cite{Lindl:PP2026}, respectively. The value of $(\rho R)_\rm{hs}T_\rm{i,hs}$ generally decreases with increasing laser pulse energy as the ion temperature falls and the areal density varies comparatively little. All plotted values exceed the lowest threshold. At $E_\rm{L} = 15$~MJ, they all fall below the two higher thresholds.

In Fig.~\ref{fig:hotspot-leng}(f), the dash-dotted lines mark thresholds of $250\,\rm{Gbar}\,(10\,\rm{kJ})^{1/2}$ from Campbell et al.~\cite{Campbell:PTRSA2021} and $330\,\rm{Gbar}\,(5\,\rm{kJ})^{1/2}$ from Lindl et al.~\cite{Lindl:PP2026}. The increase in hot spot energy partly compensates the decrease in pressure, so their product $p_\rm{hs}E_\rm{hs}^{1/2}$ generally decreases more gradually than the pressure alone. At $E_\rm{L}=15$~MJ, all plotted values fall below both pressure-based thresholds, even though the simulations predict substantial fuel burn.

All the above-mentioned theoretical ignition thresholds have been obtained disregarding $\alpha$-particle heating of the hot spot. Therefore, their comparison with the current simulation results is approximate. Some averaging conventions are different as well. In particular, Lindl et al.~\cite{Lindl:PP2026} use a burn-averaged ion temperature for the criterion in Fig.~\ref{fig:hotspot-leng}(e), whereas we use the radial average at stagnation.

\section{Selection of the beam spot size}
\label{sec:fwhm}

For a fixed focal-spot diameter, larger targets require more beamlines to cover the initial capsule surface with the same degree of overlap. A simple estimate of the beamline count $N_\rm{beam}$ includes the ratio between the capsule surface area $4\pi R_\rm{out}^2$ and the beam spot area $\pi (s_\rm{FWHM}/2)^2$ multiplied by an overlap factor $o^{}_\rm{L}$:
\begin{equation}\label{eq:beam-count}
  N_\rm{beam} = 16 o^{}_\rm{L} \left( \frac{R_\rm{out}}{s_\rm{FWHM}} \right)^2.
\end{equation}
We use $o^{}_\rm{L} = 2$ for this estimate.

\begin{figure}[htb]
  \centering
  \includegraphics[width=0.95\columnwidth]{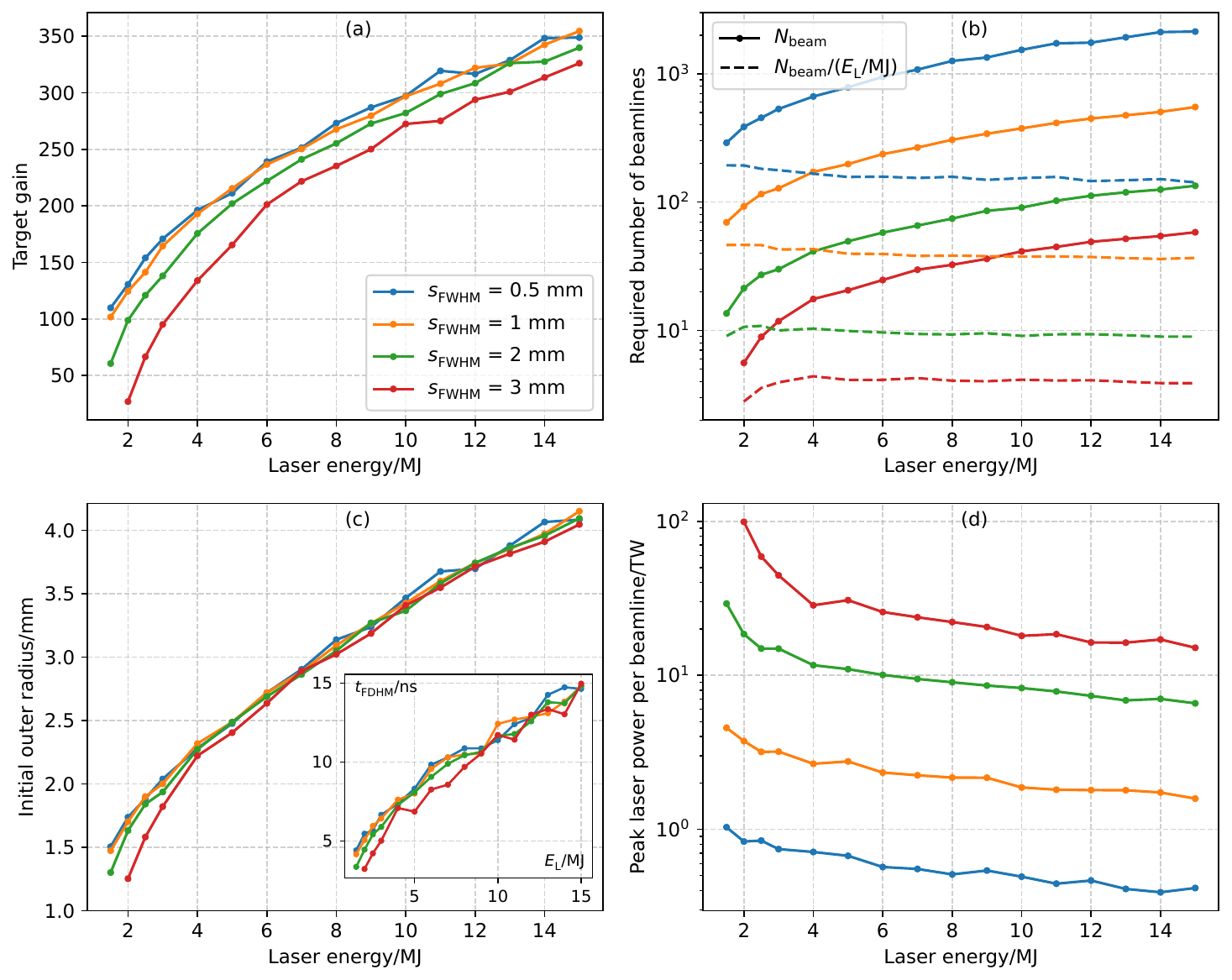}
  \caption{\label{fig:gain-fwhm}Dependencies of the following quantities on laser pulse energy $E_\rm{L}$ for different focal-spot diameters $s_\rm{FWHM}$:
  (a)~target gain $G$;
  (b)~estimated beamline count $N_\rm{beam}$ (solid lines with markers) and beamline count per megajoule of laser energy $N_\rm{beam}/(E_\rm{L}/\mathrm{MJ})$ (dashed lines);
  (c)~optimized initial target outer radius $R_\rm{out}$ and laser pulse duration at half maximum $t_\rm{FDHM}$ (inset);
  (d)~estimated peak laser power per beamline $P_\rm{max}/N_\rm{beam}$.
  The simulations use an IFAR limit of $A_\rm{if,0} = 10$. The beam overlap factor is $o^{}_\rm{L} = 2$.}
\end{figure}

The results for different focal-spot diameters are presented in Fig.~\ref{fig:gain-fwhm}, where the target and pulse parameters are optimized for each case. As seen from Fig.~\ref{fig:gain-fwhm}(c), at a given laser energy, the optimized initial outer radius $R_\rm{out}$ and the full duration at half maximum of the laser pulse $t_\rm{FDHM}$ vary little across the spot sizes tested. Thus, the beamline count decreases as $s_\rm{FWHM}^{-2}$ when the focal spot widens (Fig.~\ref{fig:gain-fwhm}(b)). Figure~\ref{fig:gain-fwhm}(a) shows that for $s^{}_\rm{FWHM} > 1$~mm, a part of radiation misses the absorbing plasma late in the implosion, reducing laser coupling and the target gain. 

Figure~\ref{fig:gain-fwhm}(d) shows the estimated peak power per beamline, $P_\rm{max}/N_\rm{beam}$, assuming that all beamlines share the power equally at the pulse peak. At a given laser energy, widening the spot increases this power as the estimated number of beamlines falls. The allowable peak power of an individual beamline depends on the pulse shape and the intensity and fluence on the optics. For example, the current NIF facility has 192 beamlines and a design peak power of 500~TW at 351~nm~\cite{DiNicola:HEDP2024}.
 
The value of $s_\rm{FWHM} = 1$~mm used for the main part of the current simulations retains most of the gain while reducing the estimated beamline count. With focal-spot zooming discussed in Sec.~\ref{sec:laser}, a wider spot could be used initially while allowing a smaller spot later in the pulse. The actual beamline count and irradiation uniformity would depend on the laser configuration.

\section{Influence of the DT gas density}
\label{sec:gasdens}

In a real ICF capsule, the initial gas density is determined by the vapor pressure at the fuel temperature, which gives $\rho_\rm{gas} \approx 0.3$~mg/cm$^3$ at 18~K and about 0.1~mg/cm$^3$ at 16~K~\cite{Wen:PS2026,Broenner:PP2026}. Published 1D simulation results have used the values of $\rho_\rm{gas}$ from $10^{-3}$~mg/cm$^3$ in Refs.~\cite{Clark:NF2007,Broenner:PP2025,Broenner:PP2026} to several mg/cm$^3$ in Refs.~\cite{Paddock:JPP2022,Wen:PS2026}. For example, Paddock et al.~\cite{Paddock:PTRSA2021} varied the DT vapor pressure and layer thicknesses in 1D HYADES simulations to select low-convergence liquid-DT designs. Lawrence et al.~\cite{Lawrence:PP2023} found in 2D DEC2D simulations that lower initial DT vapor densities reduced Rayleigh--Taylor growth at the inner shell surface during deceleration, particularly at intermediate and high mode numbers. Br\"onner et al.~\cite{Broenner:PP2026} reported better closure of the central void when reducing the gas density from 0.1 to 0.001~mg/cm$^3$ in their fast-ignition design. Wen et al.~\cite{Wen:PS2026} combined 1D Multi-IFE simulations with a simplified Rayleigh--Taylor mixing model and found an optimal gas density between 0.1 and 1~mg/cm$^3$ that maximizes the gain.

\begin{figure}[htb]
  \centering
  \includegraphics[width=0.95\columnwidth]{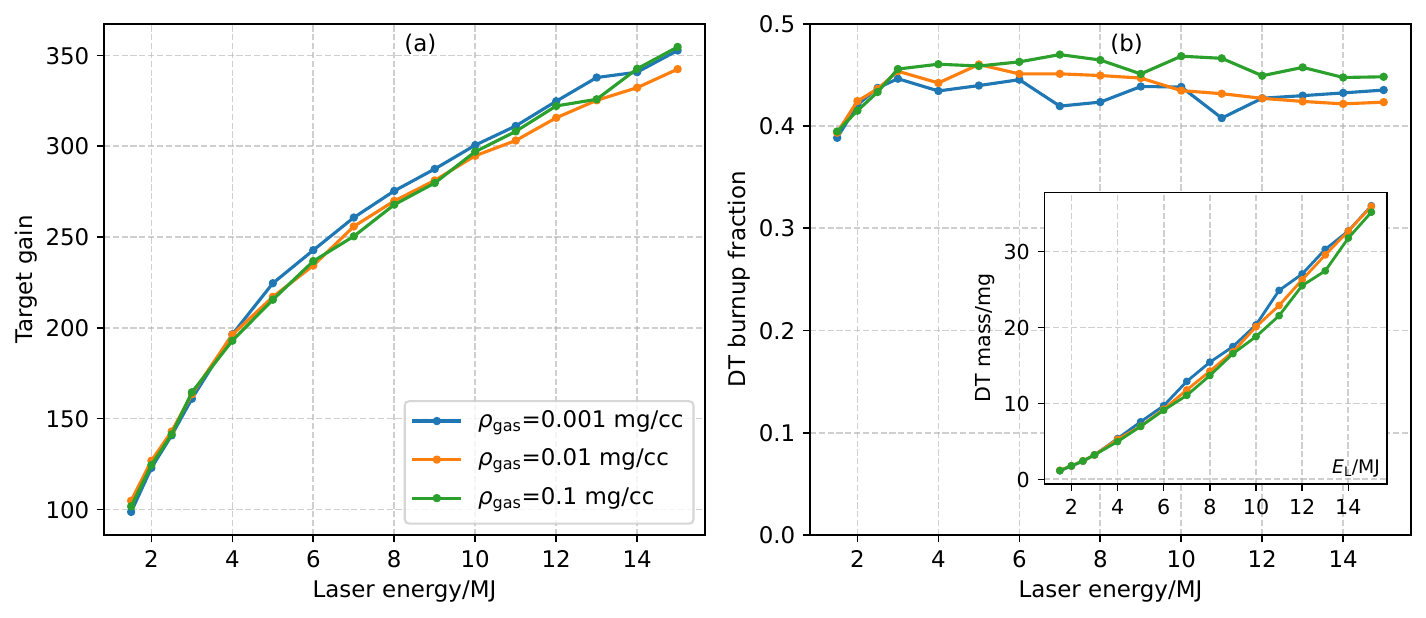}
  \caption{\label{fig:gain-gasdens}Dependence of (a)~target gain $G$, (b)~DT burnup fraction $\Phi$ and optimal fuel mass $m^{}_\rm{DT}$ (inset) on the laser pulse energy $E_\rm{L}$ for different initial DT gas densities $\rho_\rm{gas}$. The simulations use the IFAR limit of $A_\rm{if,0} = 10$.}
\end{figure}

Since a detailed study of the influence of the DT gas density goes beyond the scope of this paper, we use $\rho_\rm{gas} = 0.1$~mg/cm$^3$ as a reference value throughout the paper but also report here the results for 0.01 and 0.001~mg/cm$^3$, which evaluates the sensitivity of our simulation model to this parameter. Figure~\ref{fig:gain-gasdens} shows that the target gain and optimal DT mass marginally increase with the decrease of the gas density, with slightly lower burnup fractions.

\bibliographystyle{aipnum4-1-mre}  
\bibliography{main}

\end{document}